\documentclass[11pt,a4paper]{article}
\usepackage[title, toc]{appendix} 
\usepackage{titlesec} 
\usepackage{float}
\usepackage{multirow}
\usepackage[utf8]{inputenc} 
\usepackage{graphicx} 
\usepackage{subcaption} 
\usepackage{amsmath}
\usepackage{amsfonts}
\usepackage{amssymb}
\usepackage{bigints} 
\usepackage{relsize} 
\usepackage[top=2cm, bottom=2.5cm, left=1.5cm, right=1.5cm]{geometry}
\usepackage{multicol}
\usepackage{authblk}
\usepackage{changepage} 
\usepackage{afterpage}
\usepackage{placeins}
\usepackage{epstopdf} 
\usepackage{wrapfig}
\graphicspath{ {figures/} }
\usepackage{bm}
\usepackage{mathrsfs}
\usepackage{caption}
\usepackage{setspace}
\usepackage{ragged2e}
\usepackage{csquotes}
\usepackage[backend=biber,style=numeric,sorting=none]{biblatex}
\renewbibmacro*{in:}{%
  \ifentrytype{article}
    {}
    {\printtext{\bibstring{in}\intitlepunct}}}
\AtEveryBibitem{%
  \ifentrytype{article}{}{}}
\usepackage{abstract}

\usepackage[english]{babel}
\usepackage[hidelinks]{hyperref}

\title{\textbf{Black Holes with Dark-Matter Halos: Geometry and Stability}}

\author{{\bf Anish Das}%
    \thanks{anish@phy.iitkgp.ac.in, anishdasslg@gmail.com}}
\author{{\bf Abhisek Barman Maji}%
    \thanks{rajyavisek027@kgpian.iitkgp.ac.in}}
    
\affil{\textit{Department of Physics, IIT Kharagpur},
\textit{Kharagpur, India, 721302}}

\date{}

\begin{document}
\maketitle

\begin{abstract}

\noindent We investigate the geometry, circular geodesics, and axial
gravitational perturbations of static, spherically symmetric black
holes surrounded by anisotropic dark matter halos with nonzero radial
pressure. We compare the Dekel-Zhao, Einasto, and S\'ersic
density profiles using a common inner cutoff and a
polytropic equation of state for the radial pressure. The lapse
function obtained in the post-Schwarzschild approximation agrees
closely with the numerical solutions at low halo compactness. At higher
compactness, its accuracy depends on the density profile. For the
Dekel-Zhao $(1,4,0)$ halo, this approximation shows that the orbital
frequencies at the light ring and the innermost stable circular orbit
can be appreciably redshifted even when both radii remain close to
their Schwarzschild values. For the configurations studied, the
central curvature singularity persists. The tangential pressure
exceeds the energy density near the horizon, whereas near the light
ring, the dominant energy condition places a profile-dependent upper
bound on the radial equation-of-state parameter $w$. Under the irrotational
matter prescription, we show that $P_r\leq\rho$ throughout the
exterior is sufficient to exclude exponentially growing axial modes.
Thirteenth-order Pad\'e-resummed WKB and spectral collocation
calculations give consistent frequencies for the fundamental axial
quasinormal mode. Over the parameter ranges studied, increasing
either the halo compactness or the radial equation-of-state parameter
lowers the oscillation frequency and lengthens the damping time.
We further observe that distinct density profiles can lead to
nearly identical observables.
\end{abstract}

\section{Introduction}
\noindent Black holes are among the most remarkable predictions of
general relativity and serve as natural laboratories for testing gravity
in extreme regimes \cite{LIGOTests2016,EHT2019}. In general, they are
modelled in isolation. However, astrophysical black holes are often
surrounded by accretion disks and hot baryonic gas
\cite{ShakuraSunyaev1973,NovikovThorne1973,PageThorne1974,NarayanYi1994,YuanNarayan2014}.
At galactic centres, they can be embedded in extensive dark matter
(DM) halos \cite{Navarro1997,Cardoso2022}. Under suitable conditions,
the growth of a central seed black hole can steepen the surrounding DM
density profile and produce a DM spike
\cite{GondoloSilk1999,Ullio2001,Merritt2002,Sadeghian2013,Ferrer2017}.
The presence of such matter near the black hole can alter the spacetime
geometry and leave imprints on the relevant observables.

\noindent Gravitational waves (GWs) produced by binary black hole (BBH)
mergers offer one of the most promising ways to probe this geometry.
Since the first direct detection of GWs from GW150914 \cite{LIGO2016},
the catalogue of observed events has grown substantially. The December
2026 GWTC-6.0 release added 100 compact binary coalescence candidates,
bringing the reported total to 490 \cite{GWTC6Intro2026}. Future
observatories, including the Laser Interferometer Space Antenna (LISA)
and Cosmic Explorer, will probe complementary frequency bands and
thereby enable more precise tests of gravity in the strong-field regime
\cite{LISA2017,CosmicExplorer2019}. In the present work, we are
particularly interested in the ringdown phase following the inspiral
and merger, during which the remnant undergoes damped oscillations as
it approaches a stationary state
\cite{Pretorius2005,Campanelli2006,Baker2006}.

\noindent The linear response of a perturbed black hole
comprises a prompt signal, \textit{quasinormal ringing}, and a late-time
tail due to wave backscattering
\cite{Vishveshwara1970,Press1971,Price1972,Leaver1986}. The
quasinormal mode (QNM) frequencies are determined by the background
geometry, perturbation equations, and boundary conditions, while the
initial disturbance dictates how strongly each mode is excited
\cite{Leaver1985,KokkotasSchmidt1999,Berti2009,KonoplyaReview2011}.
For a mode with time dependence $e^{-i\omega t}$ and complex frequency
$\omega=\omega_R+i\omega_I$, the real part $\omega_R$ gives the
angular frequency of oscillation, while the imaginary part $\omega_I$
determines the damping time $\tau=1/|\omega_I|$ for $\omega_I<0$
\cite{KokkotasSchmidt1999}. Vishveshwara identified ringing in waves
scattered by a Schwarzschild black hole \cite{Vishveshwara1970}, and
Chandrasekhar and Detweiler subsequently computed its gravitational
QNM frequencies \cite{Chandrasekhar1975zza}. These studies have since
been extended to a wide range of black hole
\cite{Leaver1985,Cardoso2001Quasinormal,Berti2009,konoplya2003gravitational,Pedrotti2024,Maji2026fwa}
and wormhole spacetimes
\cite{Konoplya2005Ringing,kim2008wormhole,Maji2025qpp,alfaro2024quasinormal}.
The dependence of QNM frequencies on the remnant geometry underlies
black hole spectroscopy \cite{Dreyer2004,BertiSpectroscopy2006,Giesler2019}.

\noindent For a black hole embedded in a DM halo, the halo density and
pressure influence the geometry that governs circular orbits,
strong-field lensing, and ringdown
\cite{Barausse2014,Cardoso2022,Xavier2023,Figueiredo2023,Fonseca2025}.
A useful and well-known starting point in the literature is the
Einstein cluster \cite{Einstein1939}, in which particles move on
circular orbits in randomly oriented planes. The orbital motion of
these particles produces a nonzero tangential pressure $P_t$, while
the absence of radial motion gives $P_r=0$.
Cardoso \textit{et al.} used this construction to describe a black
hole in a Hernquist-type halo \cite{Hernquist1990,Cardoso2022}, and
Konoplya and Zhidenko obtained black hole solutions for several
galactic density profiles \cite{KonoplyaZhidenko2022}. Other related
studies developed a relativistic framework for GW emission from
extreme-mass-ratio inspirals (EMRIs) in spherical matter environments
\cite{CardosoEMRI2022} and examined how the halo profile affects
both the black hole shadow and inspiral emission \cite{Figueiredo2023}.
For ultralight DM, dynamical friction \cite{VicenteCardoso2022} and
EMRIs in scalar-field environments \cite{Duque2024} have also been
investigated.

\noindent There have been several studies on the influence of halos
on ringdown for different types of perturbations. Fonseca
\textit{et al.} combined a post-Schwarzschild (PS) expansion with
numerical solutions to study circular geodesics, light rings, and
scalar ringdown \cite{Fonseca2025}. Bhowmik \textit{et al.} examined
axial QNMs and tidal responses in Dekel-Zhao (DZ) halos and found nearly
degenerate ringdown spectra for distinct halo configurations
characterised by different profile parameters \cite{Bhowmik2026}.
Destounis and Pezzella computed axial and polar modes, including
overtones, for a black hole surrounded by a relativistic
Hernquist-type halo \cite{DestounisPezzella2026}. For slowly rotating
black holes in Hernquist and cored Dehnen halos, Destounis found that
the halo redshift accounts for most of the frequency shift observed
in both parity sectors, while the axial-polar splitting depends on
the spin and the halo's pressure response
\cite{Destounis2026RotatingHalos}.

\noindent The presence of radial pressure in equilibrium provides
another way for the surrounding halo to influence ringdown. Even
when the net radial flux vanishes, a \textit{nonzero radial velocity
dispersion} contributes to $P_r$
\cite{BowersLiang1974,HerreraSantos1997}. Zhao and Pani analysed
how radial pressure in spherical anisotropic environments affects
geodesics, axial QNMs, and tidal responses \cite{ZhaoPani2026}.
For dilute halos with a linear equation of state $P_r=w\rho$,
where $w\neq-1$ is a constant, Chen \textit{et al.} found that
the light-ring angular frequency and Lyapunov exponent acquire the
same leading-order redshift \cite{Chen2026}. In a somewhat related
scenario, Garzon \textit{et al.} studied the horizon structure and
QNMs of charged black holes with a Kiselev-type anisotropic matter
source \cite{Garzon2026}.

\noindent Previous studies have demonstrated that the gravitational
redshift induced by a surrounding halo can significantly influence
the orbital frequencies and ringdown properties of black
holes~\cite{Fonseca2025,ZhaoPani2026,Chen2026}. Furthermore, distinct
combinations of halo compactness and density profile parameters can
produce nearly degenerate axial QNM spectra~\cite{Bhowmik2026}.
These findings motivate us to investigate whether different halo
density profiles can produce nearly identical strong-field
observables even when the total halo mass, scale radius, and radial
equation of state are held fixed. 

\noindent To address these questions, we consider nine density
profiles belonging to the DZ
(DZ)~\cite{Zhao1996,Dekel2017,Freundlich2020},
Einasto~\cite{Einasto1965,Merritt2006}, and deprojected
S\'ersic~\cite{Sersic1968,PrugnielSimien1997,LimaNeto1999} families.
We then impose a common inner cutoff and adopt a phenomenological
polytropic equation of state, $P_r=w\rho^\kappa$, with particular
emphasis on the linear case $\kappa=1$. Using the PS
framework~\cite{Fonseca2025}, we examine how the radial distribution
of matter determines the leading-order gravitational redshift.

\noindent We further compare the PS approximation with numerical
solutions of the Einstein equations and investigate the influence
of the halo density profile and radial pressure on the horizon,
curvature invariants, energy conditions, and circular geodesics.
In particular, we examine how the local density and its radial
gradient determine the bounds on the radial equation-of-state parameter
imposed by the dominant energy condition. Adopting the irrotational
matter prescription of Ref.~\cite{ZhaoPani2026}, we establish that
$P_r\leq\rho$ throughout the static exterior is sufficient to exclude
exponentially growing axial modes for $\ell\geq2$. We compute the
fundamental axial QNM frequencies using the thirteenth-order
Pad\'e-resummed WKB approximation and spectral collocation, and
compare the large-$\ell$ results with the corresponding light-ring
predictions~\cite{CardosoGeodesic2009}.

\noindent The paper is organised as follows. Sections~\ref{sec2}
and~\ref{sec3} introduce the halo density profiles and the Einstein
equations for the anisotropic matter distribution, respectively.
Subsections~\ref{sec4} and~\ref{3.2} develop the PS approximation and
derive the expressions for the circular-orbit quantities,
respectively. Subsection~\ref{sec5} examines the metric functions,
horizon, curvature invariants, and energy conditions.
Section~\ref{sec8} addresses axial mode stability and the QNM
spectrum, while Sec.~\ref{sec9} compares the light-ring predictions
with the computed frequencies. We summarise our findings in
Sec.~\ref{sec10}. Throughout this work, we express radial distances
in units of the black hole mass $M_{\rm BH}$ and set $M_{\rm BH}=1$
in all plots.

\section{Dark matter profiles}\label{sec2} 

\noindent Dark matter is commonly modelled as an extended halo
surrounding a galaxy. In the case of spherical symmetry, its density
profile $\rho(r)$ specifies how the halo mass is distributed
among successive spherical shells. For a dark matter halo
of total mass $M_{\rm DM}$ and characteristic scale radius
$a$, we define the dimensionless halo compactness, in
geometrised units ($G=c=1$), as
\begin{equation}
    C_H=\frac{M_{\rm DM}}{a}.
    \label{halo_compactness}
\end{equation}
This quantity provides a global measure of the gravitational
potential due to the halo. For a fixed scale radius $a$,
an increase in $C_H$ corresponds to an increase in the total
halo mass $M_{\rm DM}$, whereas at fixed halo mass, a larger
compactness corresponds to a more spatially concentrated
distribution for a given density profile.

\noindent Halos with the same total mass and scale radius,
and hence the same compactness, can nevertheless enclose
different amounts of dark matter near the central black hole.
The profiles considered here differ in both their inner density
behaviour and the rate at which the density falls off at large
radii. Comparing these profiles at fixed $M_{\rm BH}$,
$M_{\rm DM}$, and $a$ therefore allows us to isolate the influence
of the radial distribution of matter on the black hole spacetime
and its associated observables. We first describe the underlying
halo profiles and then introduce the common inner cutoff employed
in constructing the spacetime.

\subsection{Dekel-Zhao profile}
The DZ density profile belongs to the family of
double-power-law dark matter distributions introduced by
Zhao \cite{Zhao1996}. We consider the generalised density
profile \cite{Dekel2017,Bhowmik2026}
\begin{equation}\label{8}
\rho(r) = \frac{\rho_0}
{\Big(\frac{r}{a}\Big)^{\gamma}
\Big(1+\Big(\frac{r}{a}\Big)^{\alpha}\Big)^{
\frac{\beta-\gamma}{\alpha}}}~,
\end{equation}
where $\rho_0$ denotes the characteristic density fixed by the
total dark matter mass $M_{\rm DM}$ and the characteristic scale
radius $a$ for a given set of profile parameters. The inner
slope parameter $\gamma$ determines the asymptotic behaviour of
the density at small radii. The outer slope parameter $\beta$
governs the fall-off of the density far beyond the characteristic
scale radius $a$, with $\beta>3$ ensuring the convergence of the
mass integral at large radii. The parameter $\alpha$ controls how
rapidly the logarithmic density slope changes from its inner
value $-\gamma$ to its outer value $-\beta$. In our analysis,
we fix $\alpha=1$ and $\beta=4$ and vary $\gamma$ to compare
centrally depleted ($\gamma<0$), cored ($\gamma=0$), and cuspy
($\gamma>0$) halo profiles. This comparison allows us to examine
how the inner density slope affects the spacetime geometry and
its associated observables.

\subsection{Einasto profile}
Apart from the DZ profile, another well-known density distribution
frequently used to describe galactic halos is the Einasto profile
\cite{Einasto1965,Navarro2004}. It features a logarithmic density
slope which follows a power law \cite{Graham2006}
\begin{equation}
\gamma(r)\equiv -\frac{d\ln\rho(r)}{d\ln r}
\propto r^{1/n}~,
\end{equation}
where $\rho(r)$ represents the spatial density and $n$ denotes
the Einasto index. This index governs the radial variation of
the logarithmic density slope, allowing the profile to capture
the trends observed in simulated cold dark matter halos
\cite{Navarro2004,Merritt2006}. Integrating this differential
relation yields the density distribution \cite{Acharyya2024}
\begin{equation}
\rho(r)=\rho_s\exp\biggl\{-b_n
\Big(\Big(\frac{r}{r_s}\Big)^{1/n}-1\Big)\biggr\}~.
\end{equation}
In this formulation, $r_s$ denotes a reference radius,
$\rho_s\equiv\rho(r_s)$ represents the density evaluated at
$r=r_s$, and $b_n$ is a dimensionless parameter. By absorbing
these constants into the density and radial scales, the density
profile can be re-expressed in the form \cite{Acharyya2024}
\begin{equation}
\rho(r)=\rho_0\exp\Bigl[-\Big(\frac{r}{a}\Big)^{1/n}\Bigr]~,
\end{equation}
where $\rho_0=\rho_s e^{b_n}$ is the central density and
$a=r_s/b_n^n$ is the characteristic scale radius at which
the density falls to $\rho_0/e$. The Einasto profile provides
a good fit to the spherically averaged density of simulated
dark matter halos \cite{Navarro2004,Merritt2006}. Its logarithmic
density slope tends to zero at the centre, and the density falls
off as $\exp[-(r/a)^{1/n}]$ at large radii. These properties make
it a useful point of comparison with the cored and cuspy
double-power-law profiles discussed earlier.

\subsection{S\'ersic profile}
Another well-known empirical relation used to describe galactic
profiles is the S\'ersic profile \cite{Sersic1968}. It was
introduced to characterise the surface brightness distributions
of elliptical galaxies and stellar bulges. It is described by
the projected intensity distribution
\cite{Sersic1968,GrahamDriver2005}
\begin{equation}
I(R)=I_0\exp\left[-s_n\left(\frac{R}{R_e}\right)^{1/n}\right]~,
\end{equation}
where $R_e$ represents the effective radius enclosing half of
the total luminosity, $I_0$ is the central intensity, $n$ denotes
the index governing the curvature of the profile, and $s_n$ is
a dimensionless constant dependent on $n$. For the study of
galactic dynamics, this surface brightness distribution is
frequently deprojected into a spatial mass density profile
$\rho(r)$ under the assumptions of spherical symmetry and a
constant mass-to-light ratio. Prugniel and Simien developed
a widely used approximation to the deprojected S\'ersic profile.
This formulation combines an inner power-law behaviour with an
outer exponential fall-off and is expressed as
\cite{PrugnielSimien1997,LimaNeto1999}
\begin{equation}\label{16}
\rho(r)=\rho_0\Big(\frac{r}{a}\Big)^{-p_n}
\exp\Bigl[-b_n\Big(\frac{r}{a}\Big)^{1/n}\Bigr]~,
\end{equation}
where $a$ is the scale radius and $b_n$ is a dimensionless
constant. In our analysis, we absorb $b_n$ into the definition
of the scale radius and set $b_n=1$. In order to approximately
recover the S\'ersic surface brightness profile upon projection
along the line of sight, the inner exponent $p_n$ is related
to the index $n$ as \cite{PrugnielSimien1997}
\begin{equation}
p_n=1-\frac{0.594}{n}+\frac{0.055}{n^2}~.
\end{equation}

\begin{figure}[ht]
\begin{center}
\includegraphics[width=0.75\linewidth]{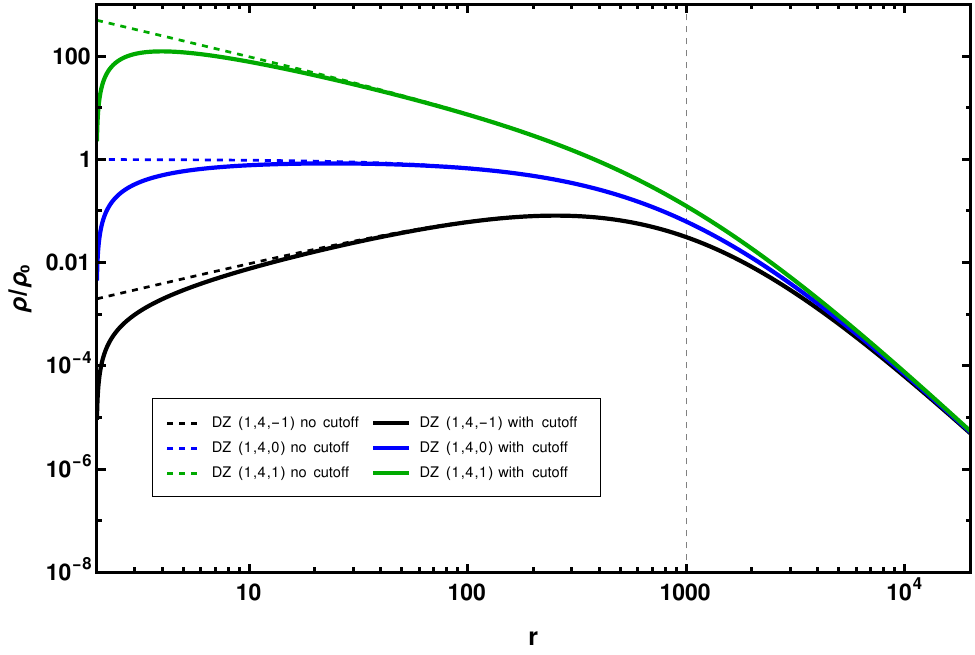}
    \caption{Radial profiles of the halo density $\rho/\rho_0$
for the DZ $(1,4,-1)$, $(1,4,0)$, and $(1,4,1)$ models,
shown with (solid curves) and without (dotted curves) the inner
cutoff. The cutoff radius is $r_{\mathrm{in}}=2M_{\mathrm{BH}}$,
and the halo scale radius is $a=1000M_{\mathrm{BH}}$.}
    \label{1a}
\end{center}
\end{figure}

\noindent Using the Prugniel-Simien approximation to the deprojected
S\'ersic profile \cite{PrugnielSimien1997} together with the
DZ and Einasto profiles, we examine how the inner density
structure and outer fall-off affect the black hole spacetime and
its observables. While the Einasto and S\'ersic profiles share
the same exponential factor for fixed $n$ and scale radius $a$,
the power-law factor $(r/a)^{-p_n}$ in the S\'ersic model yields
a central cusp for the values of $n$ considered here, whereas
the Einasto profile remains finite at the origin. This comparison
complements the DZ family, which allows the inner slope
to vary independently of the outer slope.

\noindent In order to restrict the spatial extent of the matter
distribution near the black hole, we impose an inner cutoff at
$r=r_{\rm in}$ by multiplying each halo density profile by
$\left(1-r_{\rm in}/r\right)^{\delta}$ for $r>r_{\rm in}$
and setting the halo density to zero for $r\leq r_{\rm in}$
\cite{Fonseca2025}. The cutoff may coincide with the black hole
horizon or be placed further out, for example, at $4M_{\rm BH}$
or $6M_{\rm BH}$ \cite{Bhowmik2026}. In our analysis,
\textit{we set $r_{\rm in}=2M_{\rm BH}$} and choose $\delta=1$
for simplicity.

\noindent Figure~\ref{1a} compares the density profiles with and
without the inner cutoff. All the profiles shown decrease
monotonically with $r$ for $r>a$. The untruncated DZ profiles
exhibit distinct central behaviours. The DZ $(1,4,-1)$
profile is centrally depleted, with the density rising from zero
at the centre to a maximum at $r=a/4$. The DZ $(1,4,0)$
profile has a finite central density, with $\rho/\rho_0\to 1$ as
$r\to 0$. The DZ $(1,4,1)$ profile, which corresponds to
the Hernquist model, has a central cusp with $\rho\propto r^{-1}$.
These classifications refer to the underlying profiles before the
cutoff is applied.

\noindent For the chosen parameters, differences between the
truncated and untruncated profiles become noticeable around
$r\sim20M_{\rm BH}$ and increase towards the inner boundary
in relative terms. In particular, the cutoff significantly
suppresses the density in the vicinity of the Schwarzschild
light ring ($r=3M_{\rm BH}$) and ISCO ($r=6M_{\rm BH}$).
A larger inner cutoff would further suppress the matter
distribution in the vicinity of the black hole and may
consequently modify the strong-field observables. Throughout
the present investigation, we restrict ourselves to
$r_{\rm in}=2M_{\rm BH}$.

\section{Black hole spacetimes surrounded by dark matter halos}\label{sec3}

In this section, we construct the spacetime geometry describing
a black hole embedded in an extended dark matter halo with nonzero
radial pressure. Assuming the underlying spacetime to be static
and spherically symmetric, we adopt the following metric ansatz
\cite{Cardoso2022}
\begin{equation}
ds^2=-f(r)\,dt^2+\frac{dr^2}{g(r)}+r^2d\Omega^2,
\qquad
g(r)=1-\frac{2m(r)}{r},
\end{equation}
where $f(r)$ denotes the temporal metric function governing the
gravitational redshift, $m(r)$ denotes the mass function, and
$g(r)$ is the inverse radial metric component. Since we are
interested in an anisotropic fluid with $P_r\neq 0$
\cite{ZhaoPani2026,Garzon2026}, the energy-momentum tensor
takes the form
$T^{\mu}{}_{\nu}=\text{diag}(-\rho(r),P_r(r),P_t(r),P_t(r))$.
Here, $\rho(r)$, $P_r(r)$, and $P_t(r)$ correspond to the energy
density, radial pressure, and tangential pressure, respectively.
We further choose the radial pressure to depend on the energy
density through a polytropic equation of state
$P_r=w\rho^\kappa$ \cite{ZhaoPani2026}, where $w$ denotes the
equation-of-state parameter and $\kappa$ the polytropic exponent.
The parameter $w$ has dimensions of
$[{\rm length}]^{2(\kappa-1)}$ in geometrised units
and is dimensionless for the linear equation of state
($\kappa=1$). Substituting the above line element into the
Einstein field equations yields the following system of
differential equations
\begin{equation}\label{9}
m'(r)=4\pi r^2\rho(r)~,
\end{equation}
\begin{equation}
\frac{f'(r)}{f(r)}
=\frac{2m(r)+2w(4\pi)^{1-\kappa}
r^{3-2\kappa}(m'(r))^\kappa}{r(r-2m(r))}~.
\end{equation}
For $\kappa=1$, the latter equation reduces to \cite{Chen2026}
\begin{equation}\label{1}
\frac{f'(r)}{f(r)}
=\frac{2m(r)+2wrm'(r)}{r(r-2m(r))}~.
\end{equation}
Furthermore, the conservation of the energy-momentum tensor,
$\nabla_\mu T^{\mu\nu}=0$, yields the anisotropic
Tolman-Oppenheimer-Volkoff (TOV) equation \cite{BowersLiang1974}
\begin{equation}
    P'_r(r)=-\frac{(\rho(r)+P_r(r))
    (m(r)+4\pi r^3P_r(r))}{r(r-2m(r))}
    -\frac{2}{r}(P_r(r)-P_t(r))~,
\end{equation}
where the last term accounts for the pressure anisotropy.
Using the above equation, we obtain the tangential pressure as
\begin{equation}
\begin{aligned}
P_t(r)={}&
w\left(\frac{m'(r)}{4\pi r^2}\right)^\kappa
+\frac{w\kappa(rm''(r)-2m'(r))}{8\pi r^2}
\left(\frac{m'(r)}{4\pi r^2}\right)^{\kappa-1}
\\[6pt]
&+\frac{1}{2(r-2m(r))}
\left[\frac{m'(r)}{4\pi r^2}
+w\left(\frac{m'(r)}{4\pi r^2}\right)^\kappa\right]
\times
\left[m(r)+4\pi r^3w
\left(\frac{m'(r)}{4\pi r^2}\right)^\kappa\right]~.
\end{aligned}
\end{equation}
Setting $\kappa=1$ in the above expression for $P_t(r)$,
we obtain
\begin{equation}
    P_t(r)=\frac{wm'(r)}{4\pi r^2}
    +\frac{w(rm''(r)-2m'(r))}{8\pi r^2}
    +\frac{(1+w)m'(r)}{8\pi r^2(r-2m(r))}
    \left[m(r)+wrm'(r)\right]~.
\end{equation}
For $w=0$, we recover the equations corresponding to the
Einstein cluster with vanishing radial pressure
\cite{Cardoso2022}. Although the background equations, and
energy-condition bounds are
obtained for a general polytropic equation of state, the
analytical expansions and numerical results presented below
are restricted to the linear case $\kappa=1$, unless otherwise
stated.

\subsection{Post-Schwarzschild analysis and geodesics}\label{sec4}

\noindent For a given dark matter density profile $\rho(r)$
incorporating the inner cutoff, direct integration of
Eq.~\eqref{9}, subject to the boundary condition
$m(r_{\rm in})=M_{\rm BH}$, yields
\begin{equation}
    m(r)=M_{\rm BH}+M(r),
    \label{15}
\end{equation}
where $M_{\rm BH}$ denotes the mass of the central black hole
and
\begin{equation}
    M(r)=4\pi\int_{r_{\rm in}}^{r}
    \tilde{r}^{\,2}\rho(\tilde{r})\,d\tilde{r}
\end{equation}
represents the enclosed dark matter mass for
$r > r_{\rm in}$. The total halo mass is obtained by
taking the asymptotic limit
\begin{equation}
    M_{\rm DM}=\lim_{r\to\infty}M(r)
    =4\pi\int_{r_{\rm in}}^{\infty}
    \tilde{r}^{\,2}\rho(\tilde{r})\,d\tilde{r}~.
    \label{total_halo_mass}
\end{equation}
For each density profile, the above normalisation determines
the characteristic density $\rho_0$ for a given halo
compactness $C_H$ and scale radius $a$.

\noindent Having determined the mass function $m(r)$, we obtain
the temporal metric function $f(r)$ through two complementary
approaches, namely, direct numerical integration of
Eq.~\eqref{1} and an analytical treatment based on the PS
approximation \cite{Fonseca2025}. For the latter, we use
Eq.~\eqref{15} to rewrite Eq.~\eqref{1} as
\begin{equation}
    \frac{f'(r)}{f(r)}
    =-\frac{1}{r}
    +\frac{1+2wm'(r)}{r-2M_{\rm BH}}
    \left(1-\frac{2M(r)}{r-2M_{\rm BH}}\right)^{-1}~.
    \label{lapse_PS}
\end{equation}

\noindent The PS approximation relies on the smallness of the
dimensionless quantity
$\mathcal{P}(r)=2M(r)/(r-2M_{\rm BH})$. Since the enclosed
halo mass $M(r)$ depends on the radial distribution of dark
matter, this quantity can vary across density profiles even
for the same halo compactness and scale radius. Consequently,
the accuracy of the approximation depends on both the halo
compactness and the underlying density profile.

\noindent The expansion of the inverse factor in
Eq.~\eqref{lapse_PS} converges for $|\mathcal{P}(r)|<1$.
For higher-order corrections to remain small, we require
$|\mathcal{P}(r)|\ll 1$ throughout the radial domain of
interest. Expanding the inverse factor up to third order
in $\mathcal{P}(r)$, we obtain
\begin{equation}
\begin{aligned}
\frac{f'(r)}{f(r)}
&=-\frac{1}{r}
  +\frac{1}{r-2M_{\rm BH}}
  +\frac{2wm'(r)}{r-2M_{\rm BH}}
  +\frac{2M(r)+4wm'(r)M(r)}
            {(r-2M_{\rm BH})^2} \\
&\quad+\frac{4M^2(r)+8wm'(r)M^2(r)}
            {(r-2M_{\rm BH})^3}
  +\frac{8M^3(r)+16wm'(r)M^3(r)}
            {(r-2M_{\rm BH})^4}
  +\mathcal{O}\bigl(\mathcal{P}^4\bigr)~.
\end{aligned}
\label{PS_expansion}
\end{equation}
Integrating Eq.~\eqref{PS_expansion} to the above order,
we obtain
\begin{equation}
f(r)\simeq\left(1-\frac{2M_{\rm BH}}{r}\right)
e^{F_1(r)+F_2(r)}~,
\label{21a}
\end{equation}
where the functions $F_1(r)$ and $F_2(r)$ describe the
contributions of the halo mass distribution and radial
pressure, respectively, and are given by
\begin{equation}
F_1(r)=\int\left(
\frac{2M(r)}{(r-2M_{\rm BH})^2}
+\frac{4M^2(r)}{(r-2M_{\rm BH})^3}
+\frac{8M^3(r)}{(r-2M_{\rm BH})^4}
\right)dr=I_1(r)+C_1~,
\end{equation}
\begin{equation}
\begin{aligned}
F_2(r)&=\int\left(
\frac{2wm'(r)}{r-2M_{\rm BH}}
+\frac{4wm'(r)M(r)}{(r-2M_{\rm BH})^2}
+\frac{8wm'(r)M^2(r)}{(r-2M_{\rm BH})^3}
+\frac{16wm'(r)M^3(r)}{(r-2M_{\rm BH})^4}
\right)dr\\
&=I_2(r)+C_2~.
\end{aligned}
\label{F2}
\end{equation}

\noindent Here, $C_1$ and $C_2$ are integration constants.
Defining $C_0=e^{C_1+C_2}$, we finally obtain
\begin{equation}\label{21}
f(r)\simeq C_0\left(1-\frac{2M_{\rm BH}}{r}\right)
e^{I_1(r)+I_2(r)}
=C_0f_{\rm Sch}(r)e^{I_1(r)+I_2(r)}~,
\end{equation}
where $f_{\rm Sch}(r)=(1-2M_{\rm BH}/r)$. The constant $C_0$
is determined by imposing the asymptotic flatness condition
$f(r\to\infty)\to1$. The analytical structure of $f(r)$ allows us to separate
the contribution of the central black hole from that of the
surrounding halo. Thus, $f(r)$ can be expressed as the
Schwarzschild metric function $f_{\rm Sch}(r)$ multiplied
by a redshift factor. In the Einstein cluster formalism,
this redshift is determined solely by the radial mass
distribution $M(r)$. With the introduction of nonzero
radial pressure, additional terms involving the
equation-of-state parameter $w$ enter through $F_2(r)$
and modify the gravitational redshift.

\noindent Although the general equation of state
$P_r=w\rho^\kappa$ encompasses a broad class of matter
distributions, obtaining exact closed-form solutions for
arbitrary density profiles remains a challenging task.
This is also true in the limiting case of $P_r=0$, with
a few notable exceptions, such as the Hernquist-type profile
\cite{Cardoso2022}. However, the special case $P_r=-\rho$
($w=-1$, $\kappa=1$), corresponding to the Schwarzschild
gauge, admits a considerably simpler treatment. In this
case, the Einstein field equations, together with the
asymptotic flatness condition, yield
$-g_{tt}=1/g_{rr}$, so that $f(r)=g(r)=1-2m(r)/r$.
Consequently, the spacetime geometry can be obtained
directly from the mass function for a given density profile.
Several studies have already exploited this special case
to construct analytical black hole solutions
\cite{Yang2026Burkert,KonoplyaZhidenko2026RegularHalo,
Lutfuoglu2025Dehnen,Fu2026}.

\noindent In the present work, we are interested in
investigating how different DM density profiles and
nonzero radial pressure influence the spacetime geometry,
strong-field observables, and axial stability of the
system. We therefore consider the equation of state
$P_r=w\rho^\kappa$, which allows us to examine the
effects of varying the radial pressure for a given
DM density profile.

\subsection{Analytical expressions using the post-Schwarzschild approximation}\label{3.2}
\noindent In this subsection, we examine how the dark matter halo
and its radial pressure affect circular geodesics around the
black hole. Owing to spherical symmetry, we may restrict the motion to the equatorial plane ($\theta = \pi/2$) without loss of generality. We begin with the geodesic Lagrangian, given by
\cite{Fonseca2025}
\begin{equation}
    \mathcal{L}
    =\frac{1}{2}g_{\mu\nu}\dot{x}^{\mu}\dot{x}^{\nu}
    =\frac{K}{2},
\end{equation}
where $K=0$ and $K=-1$ correspond to null and timelike geodesics,
respectively. The overdot denotes differentiation with respect to
an affine parameter for null geodesics and proper time for timelike
geodesics. Time-translation and rotational symmetries give rise to the
conserved energy $E$ and angular momentum $L$ \cite{Carroll1997GR}.

\noindent For a timelike circular orbit at radius $r_c$, the
conditions of zero radial velocity and zero radial acceleration
determine the specific energy $E_c$ and specific angular momentum
$L_c$. Using Eq.~\eqref{1} for the temporal metric function with $P_r=w\rho$\footnote{Over the radial intervals examined, the sampled
configurations with $0\leq w\leq1$ and $\kappa=1$
satisfy the null, weak, and strong energy conditions (NEC, WEC, and SEC, respectively).},
we obtain
\begin{align}
    E_c^2 &=
    f(r_c)\frac{r_c-2m(r_c)}
    {r_c-3m(r_c)-wr_cm'(r_c)},\\
    L_c^2 &=
    r_c^2\frac{m(r_c)+wr_cm'(r_c)}
    {r_c-3m(r_c)-wr_cm'(r_c)}.
\end{align}
The terms proportional to $w$ arise from the radial pressure,
with $m'(r)$ determined by the local halo density.

\noindent Imposing the circularity condition for null geodesics
gives the light-ring radius $r_{\rm LR}$. For the unstable
light ring, the radial turning-point condition relates the critical
impact parameter $b_{\rm cr}=L/E$ to $r_{\rm LR}$ through
\begin{equation}
    b_{\rm cr}^2=\frac{r_{\rm LR}^2}{f(r_{\rm LR})}.
\end{equation}
The radial pressure affects $b_{\rm cr}$ through both the location of the
light ring and the value of the temporal metric function at that radius.

\noindent For timelike geodesics, imposing
marginal radial stability in addition to circularity gives the
ISCO radius. The exact circular-orbit conditions are
\begin{equation*}
    rf'(r)-2f(r)=0 \quad \text{at } r=r_{\rm LR},\qquad
    3f(r)f'(r)+rf(r)f''(r)-2r(f'(r))^2=0 \quad \text{at } r=r_{\rm ISCO}.
\end{equation*}
For $P_r=w\rho$, we use Eq.~\eqref{1} to express these conditions
in terms of the mass function. A first iteration about the
Schwarzschild radii gives
\begin{align}
    r_{\rm LR}\simeq{}&
    \Bigl[3m(r)+wrm'(r)\Bigr]_{r=r_{\rm LR}^{(0)}},
    \\[6pt]
    r_{\rm ISCO}\simeq{}&
    \Biggl[
    6m(r)-\frac{r^2m'(r)}{m(r)}
    -\frac{wr}{m(r)}\Bigl(
    2rm'(r)+2r(m'(r))^2-10m(r)m'(r)
    \nonumber\\
    &\hspace{4em}
    {}-2rm(r)m''(r)+r^2m''(r)
    \Bigr)
    +\frac{2w^2r^2(m'(r))^2}{m(r)}
    \Biggr]_{r=r_{\rm ISCO}^{(0)}}.
\end{align}

\noindent Here, $r_{\rm LR}^{(0)}=3M_{\rm BH}$ and
$r_{\rm ISCO}^{(0)}=6M_{\rm BH}$ denote the zeroth-order values corresponding to the Schwarzschild black hole. We use the radii obtained after the first iteration
in the subsequent analytical calculations.

\noindent The angular velocities at the light ring and the ISCO,
measured with respect to the time coordinate normalised at
infinity, are
\begin{align}
    \Omega_{\rm LR}={}&
    \frac{\sqrt{f(r_{\rm LR})}}{r_{\rm LR}},
    \\[6pt]
    \Omega_{\rm ISCO}={}&
    \frac{\sqrt{f(r_{\rm ISCO})
    [m(r_{\rm ISCO})+wr_{\rm ISCO}m'(r_{\rm ISCO})]}}
    {r_{\rm ISCO}\sqrt{r_{\rm ISCO}-2m(r_{\rm ISCO})}}.
\end{align}
The Lyapunov exponent measures the rate at which a small radial
displacement from the unstable light ring grows with respect to
the same time coordinate. It is given by
\begin{equation}
    \lambda_{\rm LR}=
    \frac{\sqrt{f(r_{\rm LR})}}{r_{\rm LR}}
    \sqrt{1-(3+w)m'(r_{\rm LR})
    -wr_{\rm LR}m''(r_{\rm LR})}.
\end{equation}
In the eikonal limit ($\ell\gg 1$), $\Omega_{\rm LR}$ and
$\lambda_{\rm LR}$ determine the oscillation and damping scales
of the QNMs, respectively \cite{CardosoGeodesic2009}. Setting
$w=0$ recovers the corresponding relations for vanishing radial
pressure \cite{Fonseca2025}.

\noindent Following the prescription of Ref.~\cite{Fonseca2025},
we have extended the circular-orbit relations to include nonzero
radial pressure. The expression for $\Omega_{\rm LR}$ retains
the same form, although both $f(r_{LR})$ and $r_{\rm LR}$ depend on
$w$. To obtain explicit corrections to the Schwarzschild results,
we employ the PS approximation together with the approximations
used in Ref.~\cite{ZhaoPani2026}. The resulting corrections
depend on the halo compactness $C_H$ and the density profile.
As a representative case, we present the analytical results for
the DZ $(1,4,0)$ profile. The remaining profiles can be treated
in an analogous manner.

\noindent For the DZ \((1,4,0)\) profile, the dark matter density distribution
in Eq.~\eqref{8}, incorporating the inner cutoff, is given for
$r\geq r_{\rm in}$ by
\begin{equation}
\rho(r)=\rho_0\frac{\left(1-\frac{r_{\rm in}}{r}\right)}
{\left(1+\frac{r}{a}\right)^4}.
\end{equation}
We integrate Eq.~\eqref{9} subject to the boundary condition
\[
m(r_{\rm in})=M_{\rm BH}=\frac{r_{\rm in}}{2},
\]
where we have imposed the condition \(r_{\rm in}=2M_{\rm BH}\). This yields
\begin{equation}
m(r)=
\frac{M_{\rm DM}(r-r_{\rm in})^2
\left[a(r_{\rm in}+2r)+3rr_{\rm in}\right]}
{(a+r)^3(2a+3r_{\rm in})}
+\frac{r_{\rm in}}{2},
\end{equation}
where \(M_{\rm DM}\) denotes the total mass of the dark matter halo. In the numerical calculations, we
approximate the upper limit in Eq.~\eqref{total_halo_mass} by
a sufficiently large radius, typically $r=10^{10}M_{\rm BH}$.

\noindent
For the DZ $(1,4,0)$ profile, we employ the
PS approximation developed in Subsec.~\ref{sec4} to obtain
an explicit analytical expression for the temporal metric
function. For dilute dark matter halos with
$C_H\sim10^{-4}$ \cite{Cardoso2022}, the quadratic and cubic powers
of the halo compactness are of order $10^{-8}$
and $10^{-12}$, respectively. To elucidate the
leading contributions of the halo compactness
and radial pressure, we present the analytical
expression for the logarithmic correction $\ln \Big(f(r)/f_{\rm Sch}(r)\Big)$
through quadratic order in $C_H$. Using Eq.~\eqref{PS_expansion},
we obtain
\begin{equation}
    f(r)=\left(1-\frac{2 {M}_{\rm BH}}{r}\right)\exp \Big(A(r)\Big),
\end{equation}
where $A(\infty)=0$ and
\begin{equation}
\begin{aligned}
A(r)={}&-\frac{2 a C_H}{a+r}
\Bigg[
1+\frac{(a+r_{\rm in})[3w(a+r_{\rm in})-a]}
{(2a+3r_{\rm in})(a+r)}
-\frac{2aw(a+r_{\rm in})^2}
{(2a+3r_{\rm in})(a+r)^2}
\Bigg]\\[4pt]
&-\frac{2 a^2 C_H^2}{(a+r)^2}
\Bigg[
1+\frac{2(a+r_{\rm in})[2w(a+r_{\rm in})-2a-r_{\rm in}]}
{(2a+3r_{\rm in})(a+r)}\\
&\qquad
-\frac{3(a+r_{\rm in})^2
[w(6a^2+10ar_{\rm in}+3r_{\rm in}^2)-2a(a+r_{\rm in})]}
{(2a+3r_{\rm in})^2(a+r)^2}\\
&\qquad
+\frac{4a(a+r_{\rm in})^3[w(18a+15r_{\rm in})-2a]}
{5(2a+3r_{\rm in})^2(a+r)^3}
-\frac{4a^2w(a+r_{\rm in})^4}
{(2a+3r_{\rm in})^2(a+r)^4} 
\Bigg] +\mathcal{O}(C_H^3).
\end{aligned}
\end{equation}
Using the mass function in the first-iteration expressions
for the orbital radii, we expand to linear order in $C_H$
and in powers of $\epsilon=M_{\rm BH}/a$. For the unstable
light ring, we obtain
\begin{equation}
\begin{aligned}
r_{\rm LR}\simeq 3M_{\rm BH}\Bigg[1+\frac{C_{H} M_{\rm BH}^2}{a^2}\Bigg\{&4-39\frac{M_{\rm BH}}{a}+252\left(\frac{M_{\rm BH}}{a}\right)^2-1350\left(\frac{M_{\rm BH}}{a}\right)^3\\
&+9w\left(1-11\frac{M_{\rm BH}}{a}+79\left(\frac{M_{\rm BH}}{a}\right)^2-465\left(\frac{M_{\rm BH}}{a}\right)^3\right)\Bigg\}\Bigg].
\end{aligned}
\end{equation}

\noindent Applying the marginal-stability condition \cite{Fonseca2025} for timelike
circular orbits gives
\begin{equation}
\begin{aligned}
r_{\rm ISCO} \simeq 6M_{\rm BH}\Bigg[
1
&-\frac{320C_{H} M_{\rm BH}^2}{a^2}
+\frac{7872C_{H}M_{\rm BH}^3}{a^3}
-\frac{120384C_{H}M_{\rm BH}^4}{a^4}\\
&-w\Bigg(\frac{864C_{H} M_{\rm BH}^2}{a^2}
-\frac{26784C_{H} M_{\rm BH}^3}{a^3}
+\frac{491616C_{H} M_{\rm BH}^4}{a^4}\Bigg)
\Bigg].
\end{aligned}
\end{equation}
The leading fractional corrections to both radii are of order
$C_H(M_{\rm BH}/a)^2$. For $w\geq 0$ and $M_{\rm BH}/a\ll 1$,
these terms shift the light ring outward and the ISCO inward, in agreement with Ref.~\cite{Fonseca2025} for $w=0$.
Positive radial pressure increases the magnitude of both shifts
at this order.

\noindent For $C_H=0.1$ and $a=1000M_{\rm BH}$, the expansion parameter \(C_H(M_{\rm BH}/a)^2\) equals $10^{-7}$, although the numerical coefficients entering the fractional shifts of the light-ring and ISCO radii differ appreciably. Substituting the first-order expressions for the orbital radii into the
corresponding geodesic expressions gives the angular velocities
and the light-ring Lyapunov exponent \cite{CardosoGeodesic2009}. In deriving the following analytical expressions,
we perform a simultaneous expansion in the halo
compactness $C_H=M_{\rm DM}/a$ and the dimensionless
ratio $\epsilon=M_{\rm BH}/a$. We retain terms
up to quadratic order in $C_H$, together with
the leading finite-scale corrections proportional
to $C_H\epsilon$, $C_H^2\epsilon$ and
$C_H\epsilon^2$. The corresponding neglected
contributions are of order
$\mathcal{O}(C_H^3,C_H^2\epsilon^2,
C_H\epsilon^3)$. Since these two expansion
parameters are independent, their relative
magnitudes determine the hierarchy of the
individual corrections. The angular velocity of the unstable light ring is
\begin{equation}
\begin{aligned}
\Omega_{\rm LR}\simeq\frac{1}{3\sqrt{3}M_{\rm BH}}\Bigg[
&1-\frac{(1+w)C_{H}}{2}
+\frac{(1+6w+5w^2)C_{H}^2}{40}-\frac{(1+w)C_{H}M_{\rm BH}}{2a}\\
& +\frac{(1+2w+w^2)C_{H}^2M_{\rm BH}}{4a}+\frac{(9+13w)C_{H}M_{\rm BH}^2}{a^2}\Bigg].
\end{aligned}
\end{equation}
For a static observer at infinity, the shadow radius in impact
parameter units is $R_s=b_{\rm cr}=1/\Omega_{\rm LR}$.
Expanding $b_{\rm cr}^2$ to the same order, we obtain
\begin{equation}
\begin{aligned}
b_{\rm cr}^2 \simeq 27M_{\rm BH}^2 \Bigg[ 1
&+ (1+w)C_H
+ \frac{(7+12w+5w^2)C_H^2}{10} + \frac{(1+w)C_H M_{\rm BH}}{a}\\
&+ \frac{(1+2w+w^2)C_H^2 M_{\rm BH}}{a}
- \frac{2(9+13w)C_H M_{\rm BH}^2}{a^2}
\Bigg].
\end{aligned}
\end{equation}

\noindent The Lyapunov exponent, which measures the growth rate
of a small radial displacement from the unstable light ring, takes the form
\begin{equation}
\begin{aligned}
\lambda_{\rm LR}\simeq\frac{1}{3\sqrt{3}M_{\rm BH}}\Bigg[
&1-\frac{(1+w)C_{H}}{2}
+\frac{(1+6w+5w^2)C_{H}^2}{40}-\frac{(1+w)C_{H}M_{\rm BH}}{2a}\\
&+\frac{(1+2w+w^2)C_{H}^2M_{\rm BH}}{4a}-\frac{(9+19w)C_{H}M_{\rm BH}^2}{2a^2}\Bigg],
\end{aligned}
\end{equation}
and the angular velocity of the marginally stable timelike
orbit is
\begin{equation}
\begin{aligned}
\Omega_{\rm ISCO}\simeq\frac{1}{6\sqrt{6}M_{\rm BH}}\Bigg[
&1-\frac{(1+w)C_{H}}{2}
+\frac{(1+6w+5w^2)C_{H}^2}{40}-\frac{(1+w)C_{H}M_{\rm BH}}{2a}\\
&+\frac{(1+2w+w^2)C_{H}^2M_{\rm BH}}{4a} +\frac{(1179+3131w)C_{H}M_{\rm BH}^2}{2a^2}\Bigg].
\end{aligned}
\end{equation}

\noindent For the cored DZ $(1,4,0)$ halo, $\Omega_{\rm LR}$,
$\lambda_{\rm LR}$, and $\Omega_{\rm ISCO}$ all acquire the same
leading fractional correction, $-(1+w)C_H/2$, relative to their
respective Schwarzschild values. This common shift arises from the
halo-induced gravitational redshift, with the time coordinate
normalised at infinity. In the
extended-halo regime, $a\gg M_{\rm BH}$, the fractional shifts in
the light-ring and ISCO radii are of order $C_H(M_{\rm BH}/a)^2$,
whereas the orbital frequencies and the light-ring Lyapunov
exponent shift at order $C_H$. Thus, the halo can lower the
frequencies measured at infinity even when both orbital radii
remain close to their Schwarzschild values. Since $b_{\rm cr}=1/\Omega_{\rm LR}$, the leading
fractional increase in the shadow radius is $(1+w)C_H/2$,
even though the outward shift of the light ring is 
of the order of $C_H (M_{\rm BH}/a)^2$.

\subsection{Radial profiles of the numerical metric functions}\label{sec5} 
\begin{figure}[H]
    \centering
    \includegraphics[width=0.49\linewidth]{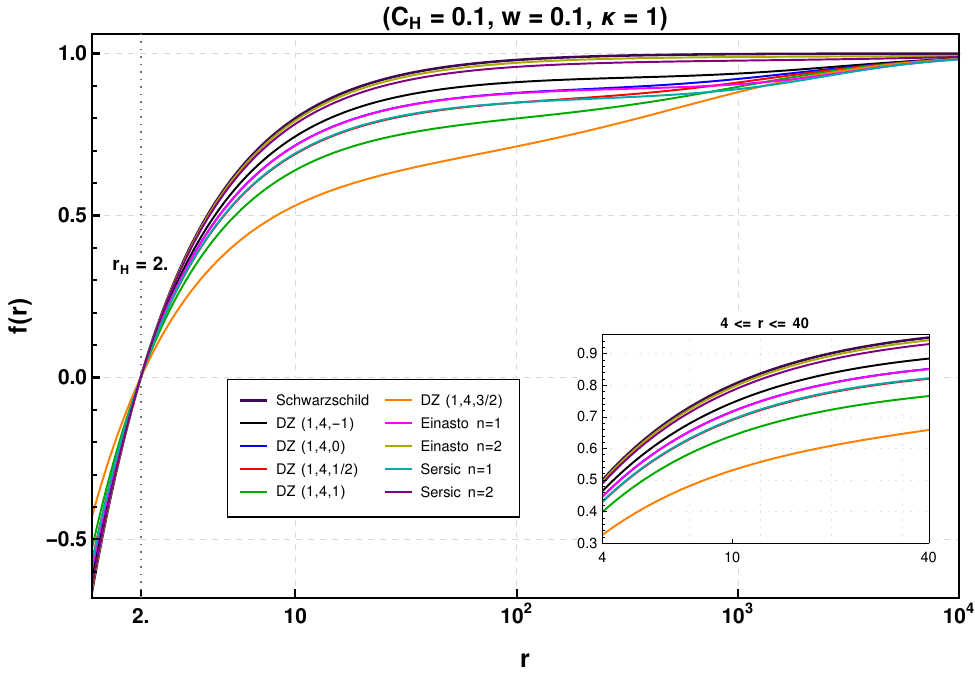}%
    \hfill
    \includegraphics[width=0.49\linewidth]{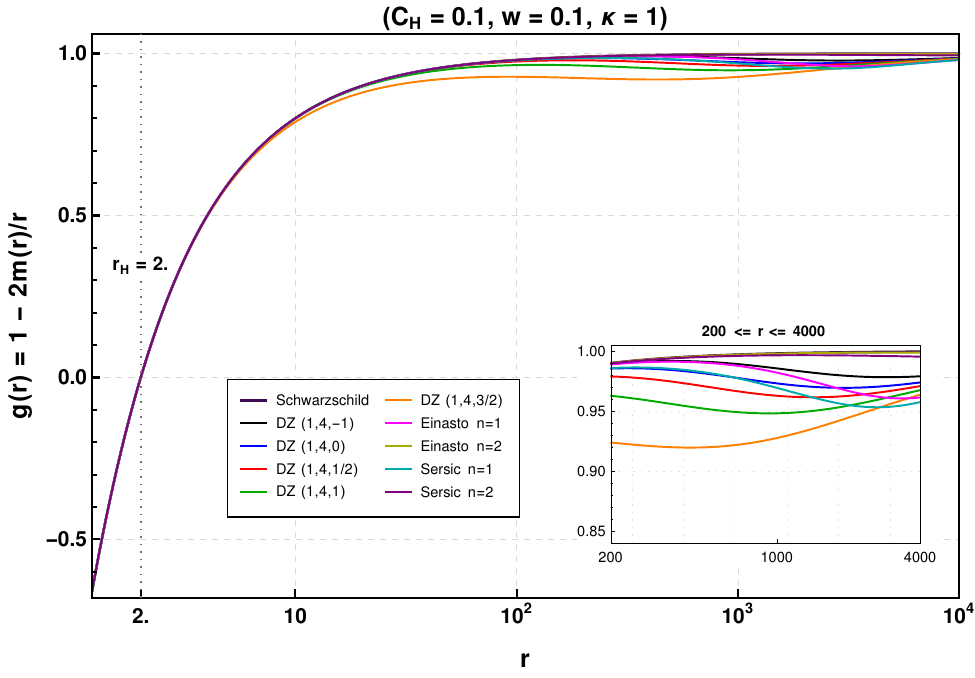}
    \caption{Radial profiles of the temporal metric function $f(r)$ (left) and
    the radial metric function $g(r)=1-2m(r)/r$ (right) for the
    DZ, Einasto, and deprojected S\'ersic halos.
    The Schwarzschild solution is shown for comparison, and the
    vertical dotted line marks the horizon at $r_{\mathrm{H}}=2M_{\mathrm{BH}}$.
    The insets show the exterior regions
    $4\leq r/M_{\mathrm{BH}}\leq 40$ (left) and
    $200\leq r/M_{\mathrm{BH}}\leq 4000$ (right).
    In both panels, $C_H=0.1$, $w=0.1$, $\kappa=1$,
    $r_{\mathrm{in}}=2M_{\mathrm{BH}}$, and $a=1000M_{\mathrm{BH}}$.}
    \label{1b}
\end{figure}

\noindent We examine the radial profiles of the metric functions $f(r)$
and $g(r)$ for different halo distributions. While $g(r)$ is
determined solely by the enclosed mass, $f(r)$ also depends
on the radial pressure. We obtain $f(r)$ by numerically integrating
Eq.~\eqref{1} subject to the condition $f(\infty)=1$.
We have numerically verified that $g(r)>0$
throughout the exterior region $r>2M_{\rm BH}$
for all configurations considered, indicating the absence of additional horizons in the
parameter range examined.

\noindent Figure~\ref{1b} illustrates the radial behaviour of the
metric functions $f(r)$ (left) and $g(r)$ (right) for the
DZ, Einasto, and S\'ersic profiles, with the inner
cutoff fixed at $r_{\rm in}=2M_{\rm BH}$. Both metric functions
vanish at $r_{\rm H}=2M_{\rm BH}$, indicating that the horizon
location remains unchanged from its Schwarzschild value for
all configurations considered. Furthermore, the adopted cutoff
ensures that the enclosed halo mass and its first derivative
satisfy $M(r_{\rm H})=M'(r_{\rm H})=0$. Consequently, the
near-horizon slope of $g(r)$ is independent of the halo profile
and retains its Schwarzschild value,
$g'(r_{\rm H})=1/(2M_{\rm BH})$. The slope of $f(r)$, however,
depends on the halo profile. This is because $g'(r_{\rm H})$
is determined by the local mass distribution, whereas $f'(r_{\rm H})$
additionally depends on the gravitational redshift induced
by the exterior halo through the asymptotic normalisation
$f(\infty)=1$.

\noindent Outside the horizon, $f(r)$ increases monotonically
towards unity. Over the radial range where the differences
among the profiles are appreciable, the Schwarzschild solution
exhibits the largest values of $f(r)$, whereas the steeply
cusped DZ $(1,4,3/2)$ profile exhibits the smallest. The cored DZ $(1,4,0)$ and Einasto \(n=1\) profiles yield nearly indistinguishable values of $f(r)$ in the vicinity of the black hole, although appreciable differences develop at radii comparable to the halo scale. At sufficiently large radii, $r\gg a$,
the enclosed halo mass approaches $M_{\rm DM}$, and both metric
functions recover the asymptotically flat behaviour
$f(r),g(r)\sim 1-2(M_{\rm BH}+M_{\rm DM})/r$, with the leading
correction governed by the total mass of the system.

\begin{figure}[ht]
    \centering
    \includegraphics[width=0.49\linewidth]{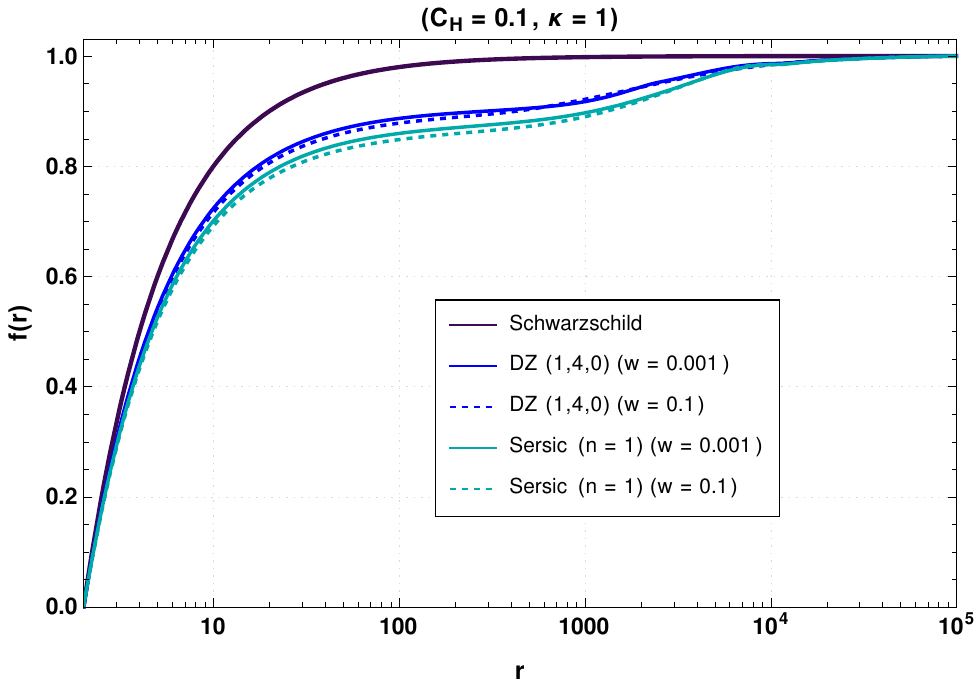}%
    \hfill
    \includegraphics[width=0.49\linewidth]{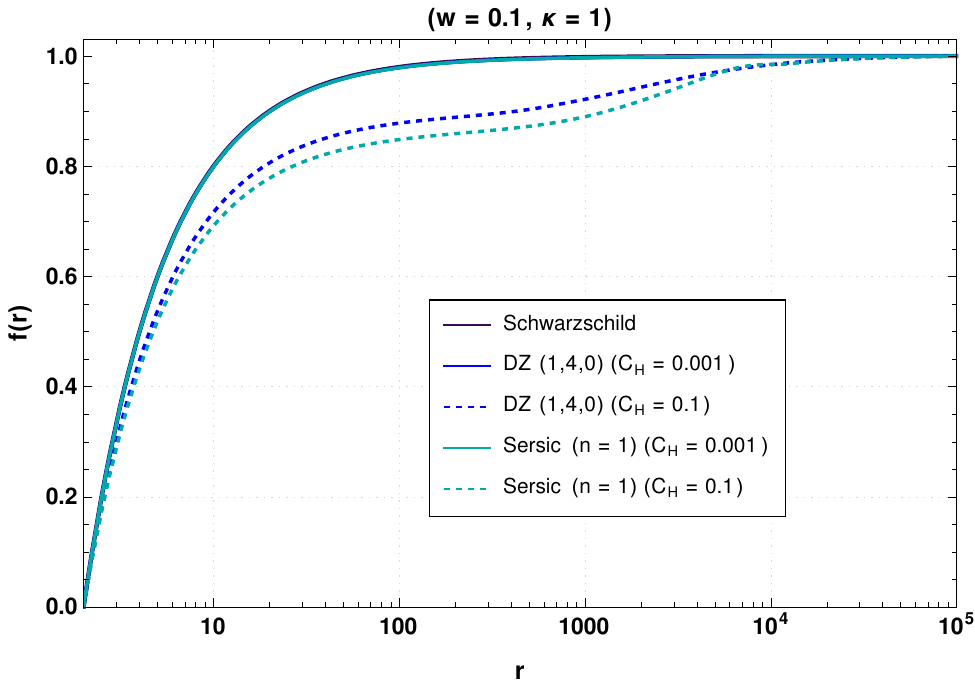}
    \caption{Radial profiles of the temporal metric function $f(r)$ for the
    DZ $(1,4,0)$ and deprojected S\'ersic ($n=1$) halos,
    with the Schwarzschild profile shown for comparison.
    The left panel varies the equation-of-state parameter $w$ at fixed
    halo compactness $C_H=0.1$, while the right panel varies $C_H$ at
    fixed $w=0.1$. In both panels, $\kappa=1$,
    $r_{\mathrm{in}}=2M_{\mathrm{BH}}$, and $a=1000M_{\mathrm{BH}}$.}
    \label{1d}
\end{figure}

\noindent In the right panel of Fig.~\ref{1b}, several curves for the radial metric function $g(r)$ cross as the ordering of the enclosed halo masses changes with radius. The local minimum observed in some of the curves corresponds to a
local maximum of the radial compactness function
$2m(r)/r=2[M_{\rm BH}+M(r)]/r$, where $M(r)$ denotes the
enclosed halo mass. The minimum is most pronounced for the Einasto and S\'ersic profiles with $n=1$ and is shallower for the DZ profiles. For the more extended Einasto and S\'ersic profiles with $n=2$, no dip is visible over the radial range shown. At large radii, the enclosed mass approaches a finite limit and $g(r)$ tends to unity for all profiles.

\noindent Figure~\ref{1d} shows how the temporal metric function $f(r)$ depends on the equation-of-state parameter $w$ (left) and the halo compactness $C_H$ (right) for the DZ $(1,4,0)$ and S\'ersic ($n=1$) profiles, chosen as representative examples.
Increasing either parameter lowers $f(r)$, with a larger reduction observed under variations in $C_H$ over the parameter ranges considered. At $C_H=0.001$, both curves nearly coincide with the Schwarzschild solution. Among the profiles studied, the Einasto and S\'ersic models with $n=2$ are the least sensitive to changes in either parameter, while the DZ $(1,4,3/2)$ profile is the most sensitive. The corresponding plots for the remaining
profiles are omitted for brevity.

\begin{figure}[ht]
    \centering
    \includegraphics[width=0.49\linewidth]{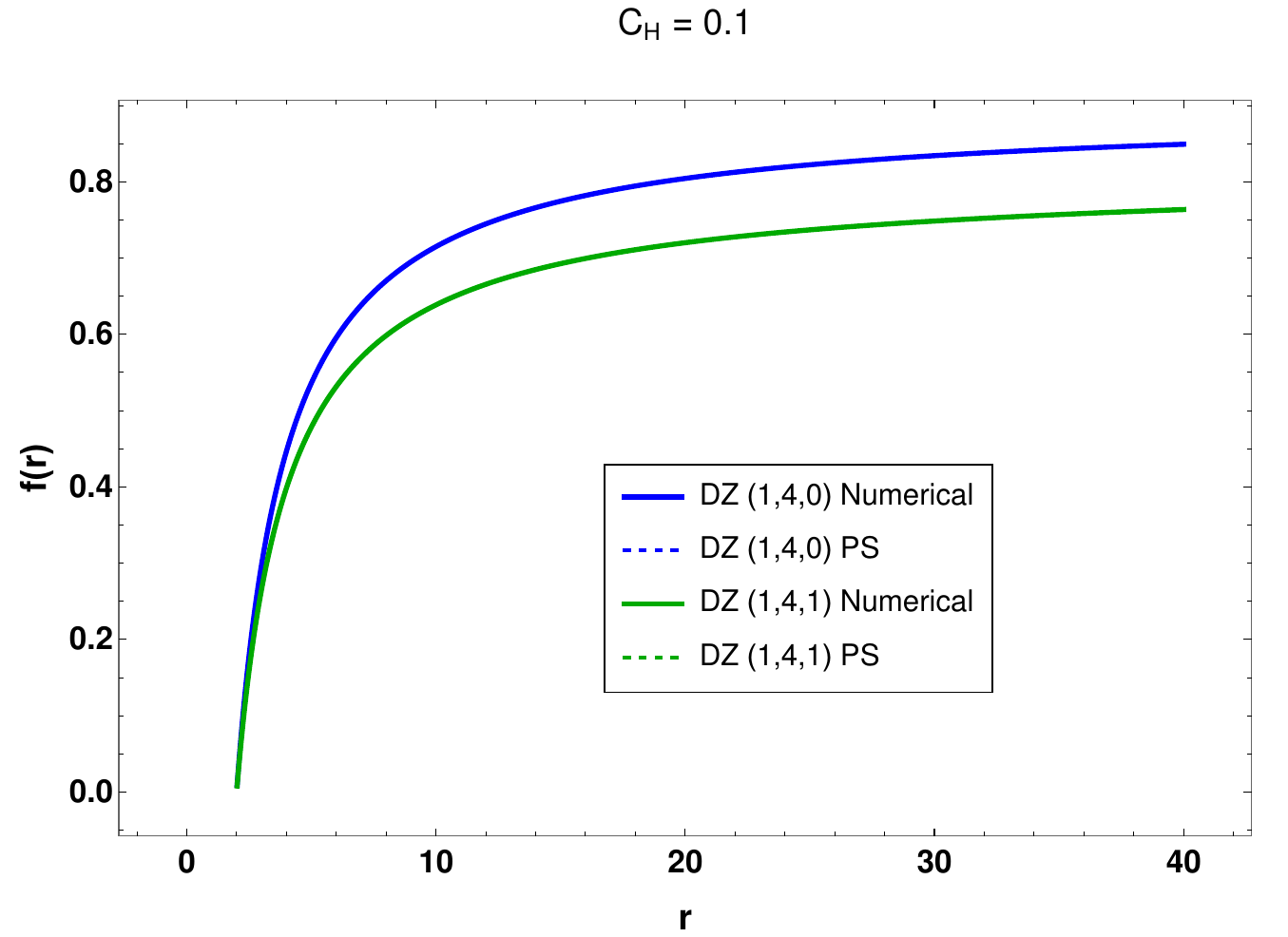}%
    \hfill
    \includegraphics[width=0.49\linewidth]{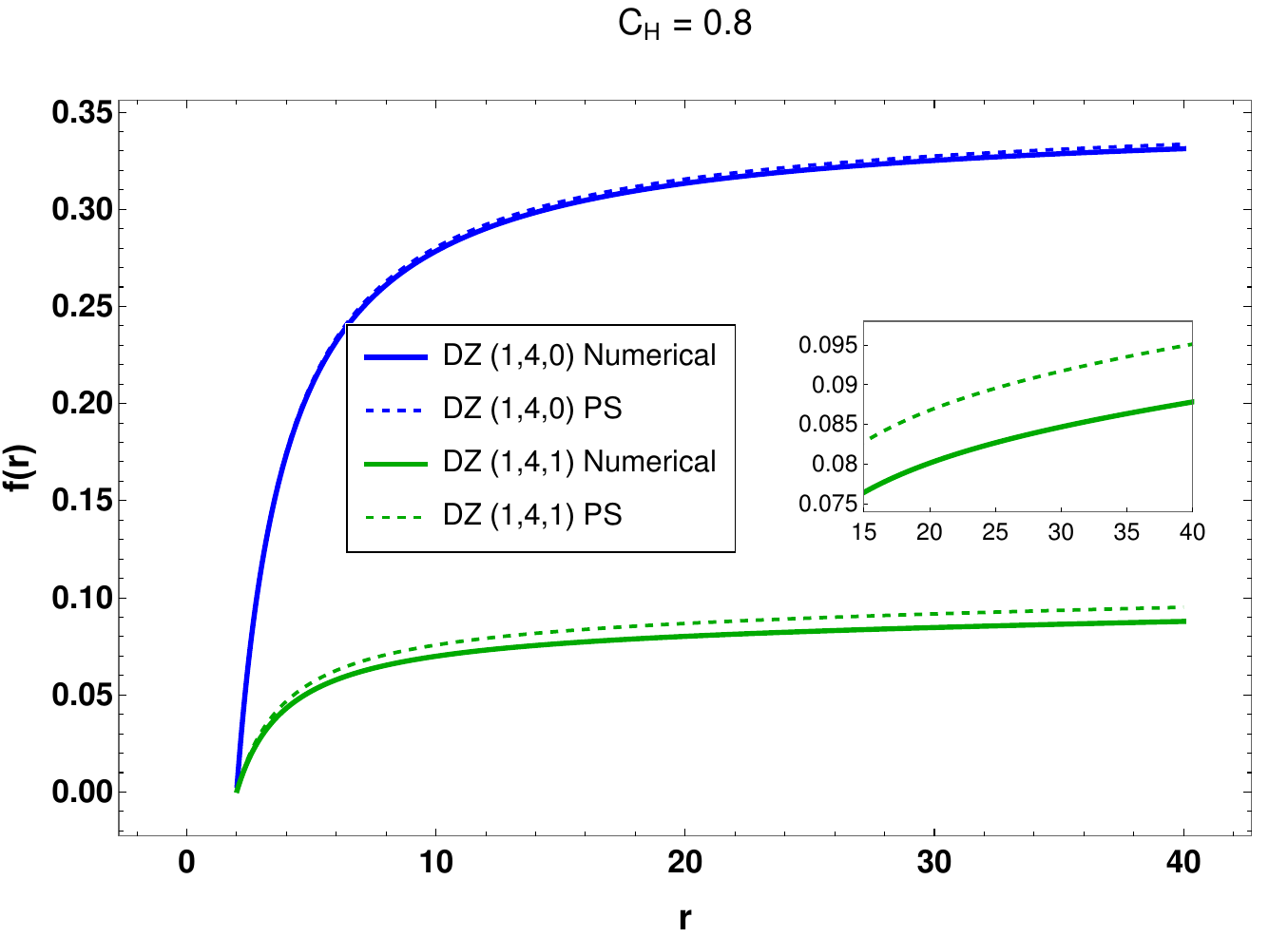}
    \caption{Comparison of the numerical and PS results for $f(r)$
    for the DZ $(1,4,0)$ and $(1,4,1)$ profiles. The left and right panels
    correspond to halo compactness $C_H=0.1$ and $C_H=0.8$, respectively.
    Both panels use $\kappa=1$, $w=0.1$, an inner cutoff
    $r_{\mathrm{in}}=2M_{\mathrm{BH}}$, and a halo scale radius
    $a=1000M_{\mathrm{BH}}$.}
    \label{1dd}
\end{figure}

\noindent Figure~\ref{1dd} compares the numerical solution for $f(r)$ with its PS approximation for the DZ $(1,4,0)$ and DZ $(1,4,1)$ profiles, the latter representing the Hernquist halo with the adopted inner cutoff. At $C_H=0.1$, the numerical and analytical curves exhibit excellent agreement for both profiles. As the compactness increases to $C_H=0.8$, the deviations are more pronounced for DZ $(1,4,1)$ than for DZ $(1,4,0)$. These observations indicate that the accuracy of the PS approximation at higher compactness depends on the halo density profile. This difference can be understood from the expansion
parameter $\mathcal{P}(r)$. For a given halo compactness
and scale radius, the Hernquist profile encloses more
mass at small radii than the cored DZ $(1,4,0)$ profile,
resulting in a larger value of $\mathcal{P}(r)$ and
hence larger higher-order corrections. For dilute halos
with $C_H\lesssim10^{-4}$~\cite{Cardoso2022}, the
higher-order corrections are expected to be small.

\subsection{Curvature invariants}

\begin{figure}[ht]
    \centering
    \includegraphics[width=0.49\linewidth]{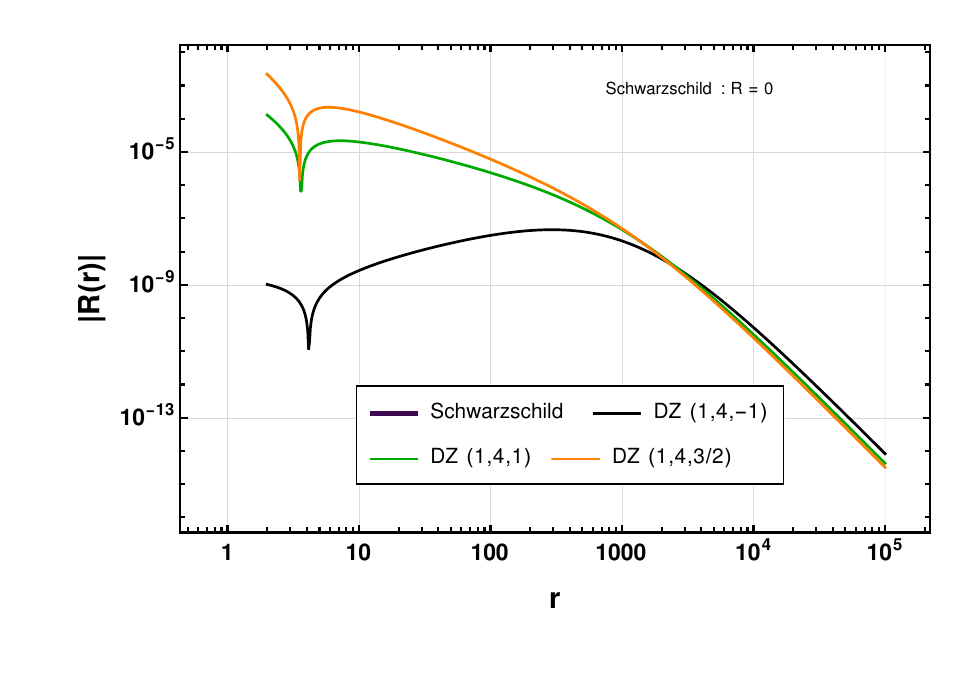}%
    \hfill
    \includegraphics[width=0.49\linewidth]{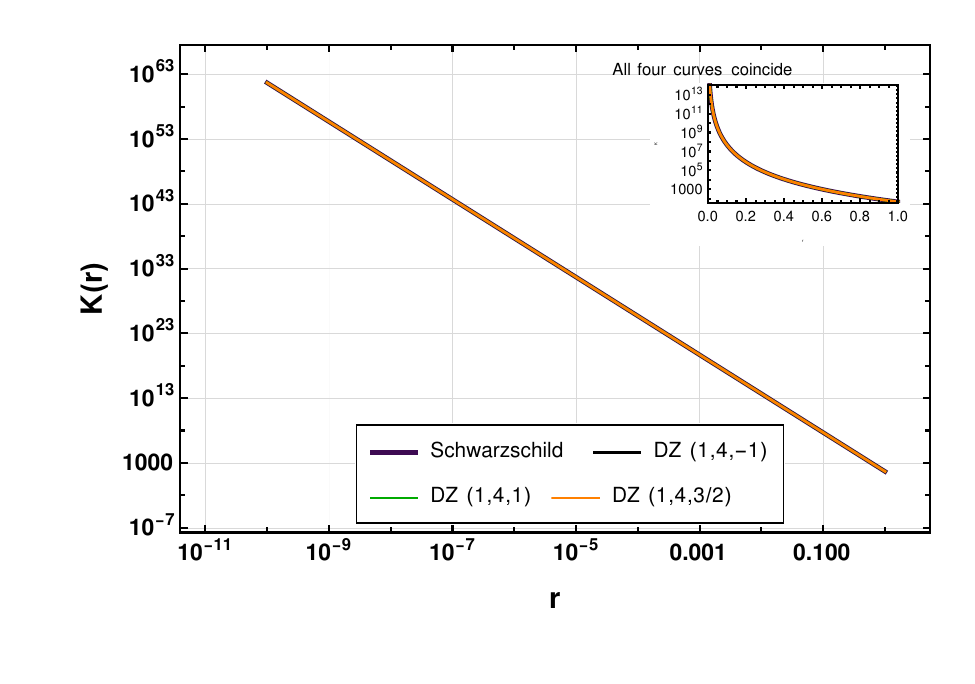}
    \caption{Radial dependence of the magnitude of the Ricci scalar $|R|$ (left panel) and
    the Kretschmann scalar $K=R_{\mu\nu\rho\sigma}R^{\mu\nu\rho\sigma}$
    (right panel) for different dark matter density profiles. Both panels
    use $C_H=0.1$, $w=0.1$, $\kappa=1$, $r_{\rm in}=2M_{\rm BH}$, and $a=1000M_{\mathrm{BH}}$.}
    \label{1e}
\end{figure}

\noindent Curvature invariants provide a coordinate-independent way to
characterise the geometry of a black hole surrounded by a dark matter
halo. The Ricci scalar $R$ depends on the local energy density
and pressures through the trace of the Einstein equations,
while the Kretschmann scalar
$K=R_{\mu\nu\alpha\beta}R^{\mu\nu\alpha\beta}$ also captures
the curvature that persists in vacuum. For an anisotropic fluid,
the trace relation gives $R=8\pi(\rho-P_r-2P_t)$~\cite{Carroll1997GR},
which reduces to $R=8\pi(0.9\rho-2P_t)$ for $w=0.1$ and $\kappa=1$.
Figure~\ref{1e} illustrates the radial variation of $|R|$ and $K$.
The pronounced
minimum in $|R|$ occurs as $P_t/\rho$ approaches $0.45$,
at which the density and pressure contributions to $R$ cancel.
At sufficiently large radii, $|R|$ approaches
zero as the halo density and pressures decay. 

\noindent The Kretschmann scalar reveals the central curvature
singularity. Inside the cutoff radius, the spacetime is locally Schwarzschild and hence \(K=48M_{\rm BH}^2/r^6\). Outside the horizon, the contribution of the halo to the Kretschmann scalar depends on the underlying density profile. Departures from the Schwarzschild value become appreciable at smaller radii for steeper cuspy profiles. As $r\to\infty$, all profiles exhibit the same $r^{-6}$
fall-off, with the leading coefficient determined by the
total mass~\cite{Cardoso2022},
\begin{equation}
K(r)\sim\frac{48\bigl(M_{\mathrm{BH}}+M_{\mathrm{DM}}\bigr)^2}{r^6}.
\end{equation}

\subsection{Energy conditions}

\noindent We now examine the standard energy conditions for the
anisotropic dark matter halos considered in this work. In
particular, we investigate how the underlying density profile
and the radial equation-of-state parameter $w$ influence the fulfilment
of these conditions at different radial distances from the
black hole. By combining the anisotropic TOV equation
with the field equation for $f(r)$, we can express the
tangential pressure as \cite{Fonseca2025}
\begin{equation}
    P_t=P_r+\frac{r}{2}\frac{dP_r}{dr}
    +\frac{(m+4\pi r^3P_r)(\rho+P_r)}{2(r-2m)}.
    \label{TOV_anisotropic}
\end{equation}
Substituting the polytropic equation of state
$P_r=w\rho^\kappa$, we obtain
\begin{equation}
    P_t=w\rho^\kappa
    +\frac{\kappa wr}{2}\rho^{\kappa-1}\rho'
    +\frac{(m+4\pi wr^3\rho^\kappa)(\rho+w\rho^\kappa)}
          {2(r-2m)},
    \label{Pt_polytropic}
\end{equation}
where $\rho'=d\rho/dr$.\footnote{For brevity, we suppress the
explicit radial dependence of the relevant quantities throughout
this section.} Evidently, the tangential pressure depends on
the local density, its radial gradient, and the total enclosed
mass. Consequently, even for a common radial equation of state,
different halo density profiles can yield different tangential
pressures, leading to profile-dependent and
radius-dependent constraints on $w$.

\noindent For the anisotropic stress tensor
$T^\mu{}_\nu=\operatorname{diag}(-\rho,P_r,P_t,P_t)$, the
dominant energy condition (DEC) implies the null and weak energy
conditions (NEC and WEC). Imposing the strong energy condition
(SEC) as well gives the following necessary and sufficient
pointwise bounds for all four conditions to hold \cite{Poisson2004}
\begin{equation}
    \rho\geq0,\qquad
    -\rho\leq P_r\leq\rho,\qquad
    -\frac{\rho+P_r}{2}\leq P_t\leq\rho~.
\label{EC_general}
\end{equation}
The lower bound on $P_t$ follows from $\rho+P_r+2P_t\geq0$.
Since $P_r\leq\rho$, it also ensures $P_t\geq-\rho$.
For $\rho>0$, substituting $P_r=w\rho^\kappa$ into
Eq.~\eqref{EC_general} and dividing by $\rho$, we obtain
\begin{align}
    |w|\rho^{\kappa-1}&\leq1,
    \label{radial_DEC_general}\\
    -\frac{1+w\rho^{\kappa-1}}{2}
    &\leq\frac{P_t}{\rho}\leq1.
    \label{tangential_EC_general}
\end{align}
For $\kappa=1$, the radial DEC bound reduces to $|w|\leq1$.
For $\kappa>1$, it depends on the local density. 

\begin{figure}[H]
    \centering
    \includegraphics[width=0.49\linewidth]{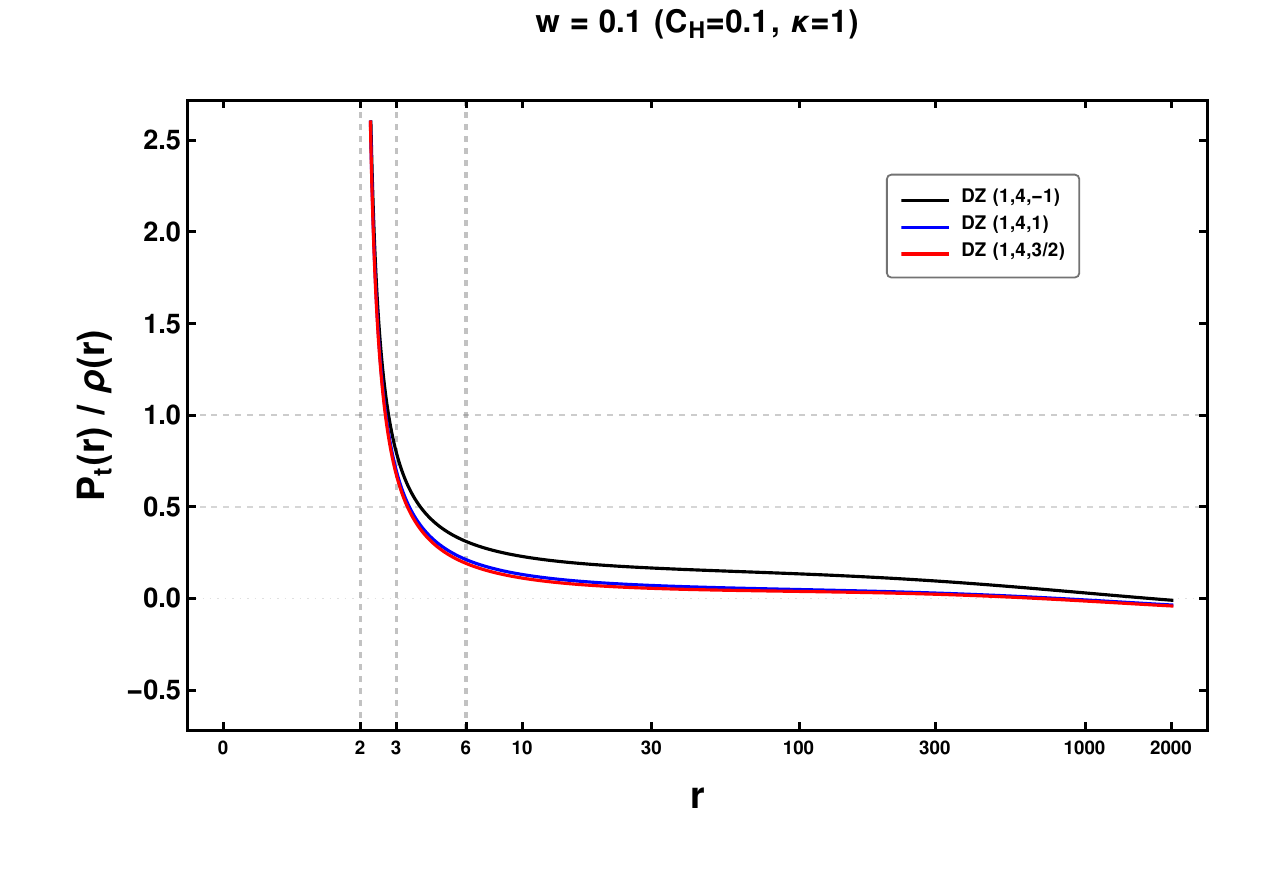}%
    \hfill
    \includegraphics[width=0.49\linewidth]{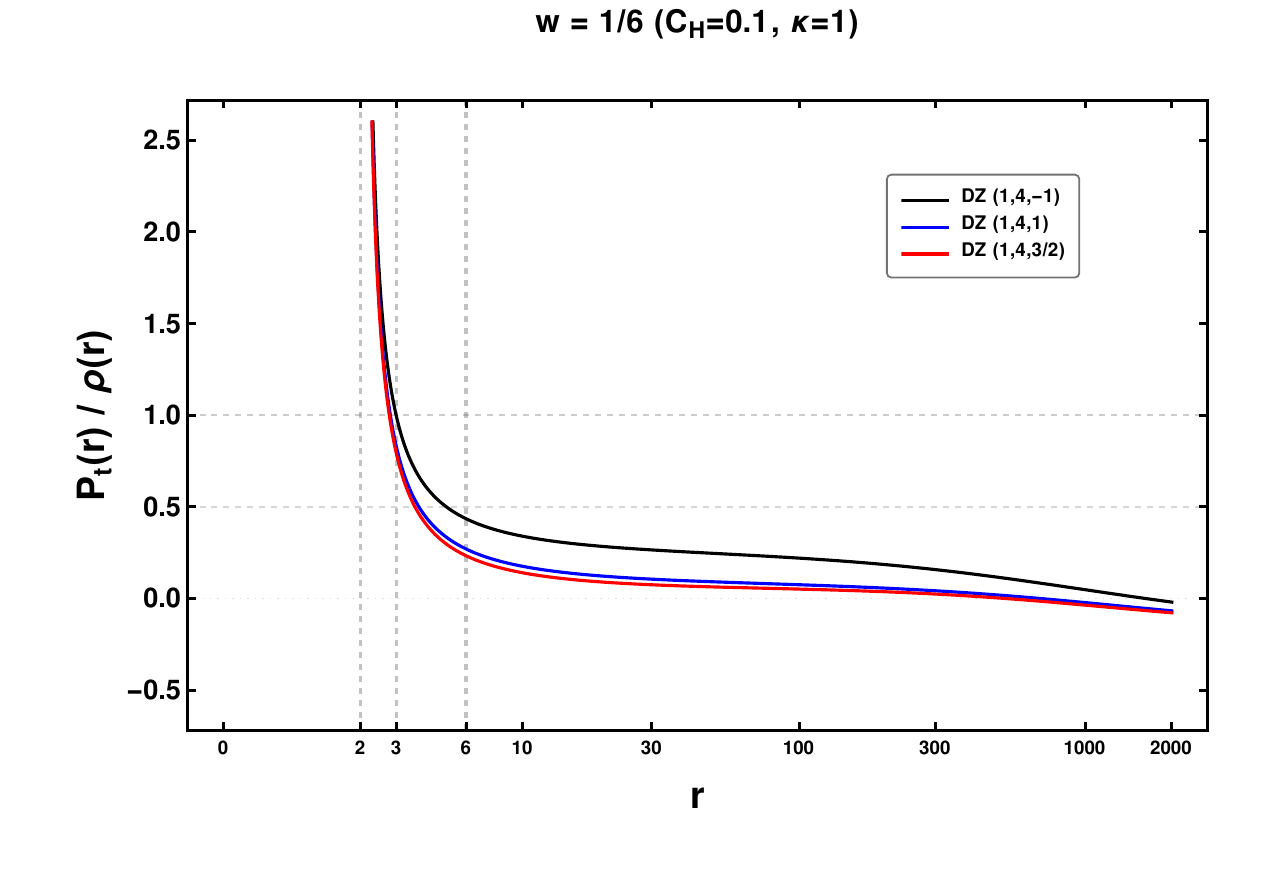}
    \caption{Tangential pressure-to-density ratio $P_t/\rho$ versus radius
for three different dark matter profiles at $w=0.1$ (left) and $w=1/6$ (right).
Both panels use $C_H=0.1$, $\kappa=1$, $r_{\rm in}=2M_{\rm BH}$, and $a=1000M_{\mathrm{BH}}$.}
    \label{1f}
\end{figure}

\noindent For the configurations illustrated in Fig.~\ref{1f}, the NEC,
WEC, and SEC are satisfied over the radial interval shown.
For $r_{\rm in}=2M_{\rm BH}$, however, the
tangential pressure exceeds the energy density throughout
$2M_{\rm BH}<r\leq2.5M_{\rm BH}$, violating the DEC. This
violation can extend beyond $2.5M_{\rm BH}$, since the radius
at which $P_t$ first falls to $\rho$ depends on the halo profile
and the radial equation of state. Near the light ring and the
ISCO, the DEC can be satisfied for suitable values of $w$.
The resulting bounds are local to the radius at which the
condition is evaluated.

\noindent Figure~\ref{1f} shows the radial variation of $P_t/\rho$
for three DZ profiles at $w=0.1$ and $w=1/6$. We use the
Schwarzschild light-ring radius, $r=3M_{\rm BH}$, as a common
reference. For $a=1000M_{\rm BH}$ and $C_H=0.1$, the DZ
$(1,4,-1)$ profile satisfies the tangential DEC bound at
$w=0.1$ and nearly saturates it at $w=1/6$. In contrast, both
the DZ $(1,4,1)$ and $(1,4,3/2)$ profiles remain below the
upper bound at both values of $w$. For $\kappa=1$, solving
$P_t=\rho$ at this reference radius yields upper bounds on $w$
of approximately $0.1671$, $0.2504$, and $0.2839$ for DZ
$(1,4,-1)$, $(1,4,1)$, and $(1,4,3/2)$, respectively.
The Hernquist result is close to $w=1/4$~\cite{ZhaoPani2026}.

\noindent A systematic investigation of the global
admissibility of these matter configurations
and the constraints imposed by the energy
conditions on alternative radial pressure
prescriptions lies beyond the scope of the
present work.

\section{Axial perturbations and stability of the black hole spacetime}\label{sec8} 
Having examined the background geometry, curvature invariants,
and energy conditions, we now employ linear perturbation theory
to study the stability of the spacetime against axial gravitational
perturbations and the influence of the halo on black hole ringdown.

\subsection{Axial gravitational perturbation equations}

\noindent On a
spherically symmetric background, axial perturbations of multipole
order $\ell$ have parity $(-1)^{\ell+1}$. We adopt the irrotational
prescription of Ref.~\cite{ZhaoPani2026}, which determines the axial
fluid velocity perturbation in terms of the metric perturbations.
For each radiative multipole $\ell\geq2$, the axial master variable
$\Psi_\ell(t,r_*)$ then satisfies
\begin{equation}
\left[
-\frac{\partial^2}{\partial t^2}
+\frac{\partial^2}{\partial r_*^2}
-V_{\rm axial}(r)
\right]\Psi_\ell(t,r_*)=0,
\qquad
\frac{dr_*}{dr}=\frac{1}{\sqrt{f(r)g(r)}} ,
\label{eq:axial_master_wave}
\end{equation}
where $r_*$ is the tortoise coordinate. The corresponding effective
potential is~\cite{ZhaoPani2026}
\begin{equation}
V_{\rm axial}(r)
=f(r)\left[
\frac{\ell(\ell+1)-6m(r)/r}{r^2}
+4\pi\bigl(\rho(r)-P_r(r)\bigr)
\right].
\label{eq:axial_potential_stability}
\end{equation}
The halo enters through both the background geometry, encoded in
$f(r)$ and the mass function $m(r)$, and the local difference $\bigl(\rho(r)-P_r(r)\bigr)$.
In the absence of the halo, $m(r)=M_{\rm BH}$,
$f(r)=1-2M_{\rm BH}/r$, and Eq.~\eqref{eq:axial_potential_stability}
recovers the Schwarzschild Regge-Wheeler potential \cite{Regge-Wheeler1957}.

\noindent For the polytropic equation of state $P_r=w\rho^\kappa$,
the mass equation $m'(r)=4\pi r^2\rho(r)$ gives
\begin{equation}
V_{\rm axial}(r)
=f(r)\left[
\frac{\ell(\ell+1)}{r^2}
-\frac{6m(r)}{r^3}
+\frac{m'(r)}{r^2}
-w(4\pi)^{1-\kappa}
 \frac{[m'(r)]^\kappa}{r^{2\kappa}}
\right],
\label{eq:axial_potential_polytropic}
\end{equation}
where a prime denotes differentiation with respect to $r$.
For the linear equation of state, $\kappa=1$, the density and
pressure terms combine to give
\begin{equation}
V_{\rm axial}(r)
=f(r)\left[
\frac{\ell(\ell+1)}{r^2}
-\frac{6m(r)}{r^3}
+(1-w)\frac{m'(r)}{r^2}
\right].
\label{eq:axial_potential_linear}
\end{equation}

\noindent Before examining the radial profiles of the potential
and computing the QNM frequencies, we establish a sufficient
condition for axial mode stability. The sign of the potential is
most transparent in Eq.~\eqref{eq:axial_potential_stability}.
Throughout the static exterior, $f(r)>0$ and
$g(r)=1-2m(r)/r>0$. Hence $6m(r)/r<3$, and for every $\ell\geq2$,
\begin{equation}
\ell(\ell+1)-\frac{6m(r)}{r}
>\ell(\ell+1)-3\geq3.
\end{equation}
The geometric term in the square brackets of
Eq.~\eqref{eq:axial_potential_stability} is therefore strictly
positive. The matter term is nonnegative wherever $P_r\leq\rho$.
For $P_r=w\rho$ with $\rho\geq0$, this inequality holds for
$w\leq1$. For $P_r=w\rho^\kappa$, it requires
\begin{equation}
w\rho(r)^{\kappa-1}\leq1
\qquad\text{wherever }\rho(r)>0.
\label{eq:axial_pressure_bound}
\end{equation}
In vacuum, $\rho=P_r=0$ and the matter term vanishes. Under these
conditions, $V_{\rm axial}(r)>0$ throughout the static
exterior. This criterion involves only the radial pressure and
places no separate bound on $P_t$. A related positivity argument
was applied to regular black holes supported by dark matter halos
with $P_r=-\rho$ in Ref.~\cite{KonoplyaZhidenko2026RegularHalo}.

\noindent To connect the sign of the potential to mode stability,
we use the integral argument of Ref.~\cite{Kimura2017SDeformation}.
Writing $\Psi_\ell(t,r_*)=e^{-i\omega t}\Phi_\ell(r_*)$, with
$\omega=\omega_R+i\omega_I$, reduces
Eq.~\eqref{eq:axial_master_wave} to
\begin{equation}
\left(-\frac{d^2}{dr_*^2}+V_{\rm axial}\right)\Phi_\ell
=\omega^2\Phi_\ell .
\label{eq:axial_radial_stability}
\end{equation}
For the asymptotically flat configurations considered here,
$V_{\rm axial}\to0$ at the horizon and at spatial infinity.
The QNM boundary conditions select a purely ingoing wave
at the future horizon and a purely outgoing wave at infinity,
\begin{equation}
\Phi_\ell(r_*)\sim
\begin{cases}
A_H e^{-i\omega r_*},      & r_*\to-\infty,\\[2pt]
A_\infty e^{+i\omega r_*}, & r_*\to+\infty.
\end{cases}
\label{eq:axial_stability_bc}
\end{equation}

\noindent Suppose that a growing mode exists, so that $\omega_I>0$.
Equation~\eqref{eq:axial_stability_bc} then implies that its radial
amplitude decays as $e^{\omega_I r_*}$ at the horizon and as
$e^{-\omega_I r_*}$ at infinity. Its radial derivative has the same
decay at each end. Thus, the radial function of a growing mode is square
integrable, and the boundary term
$[\Phi_\ell^*\,d\Phi_\ell/dr_*]_{-\infty}^{+\infty}$ vanishes.
Multiplying Eq.~\eqref{eq:axial_radial_stability} by $\Phi_\ell^*$
and integrating by parts gives
\begin{equation}
\omega^2\int_{-\infty}^{+\infty}|\Phi_\ell|^2\,dr_*
=
\int_{-\infty}^{+\infty}
\left[
\left|\frac{d\Phi_\ell}{dr_*}\right|^2
+V_{\rm axial}|\Phi_\ell|^2
\right]dr_* .
\label{eq:axial_stability_integral}
\end{equation}

\noindent For a nontrivial mode, the integral multiplying $\omega^2$ is positive. The
integral on the right is real and nonnegative, so $\omega^2$ must
also be real and nonnegative. Its imaginary part therefore gives
$2\omega_R\omega_I=0$. Since $\omega_I>0$ by assumption, this
requires $\omega_R=0$, in which case $\omega^2=-\omega_I^2<0$.
The contradiction excludes exponentially growing modes. Hence the
black hole-halo configurations satisfying the pressure bound above
are mode stable against axial gravitational perturbations with
$\ell\geq2$ under the adopted irrotational prescription.

\begin{figure}[ht]
    \centering
    \includegraphics[width=0.49\linewidth]{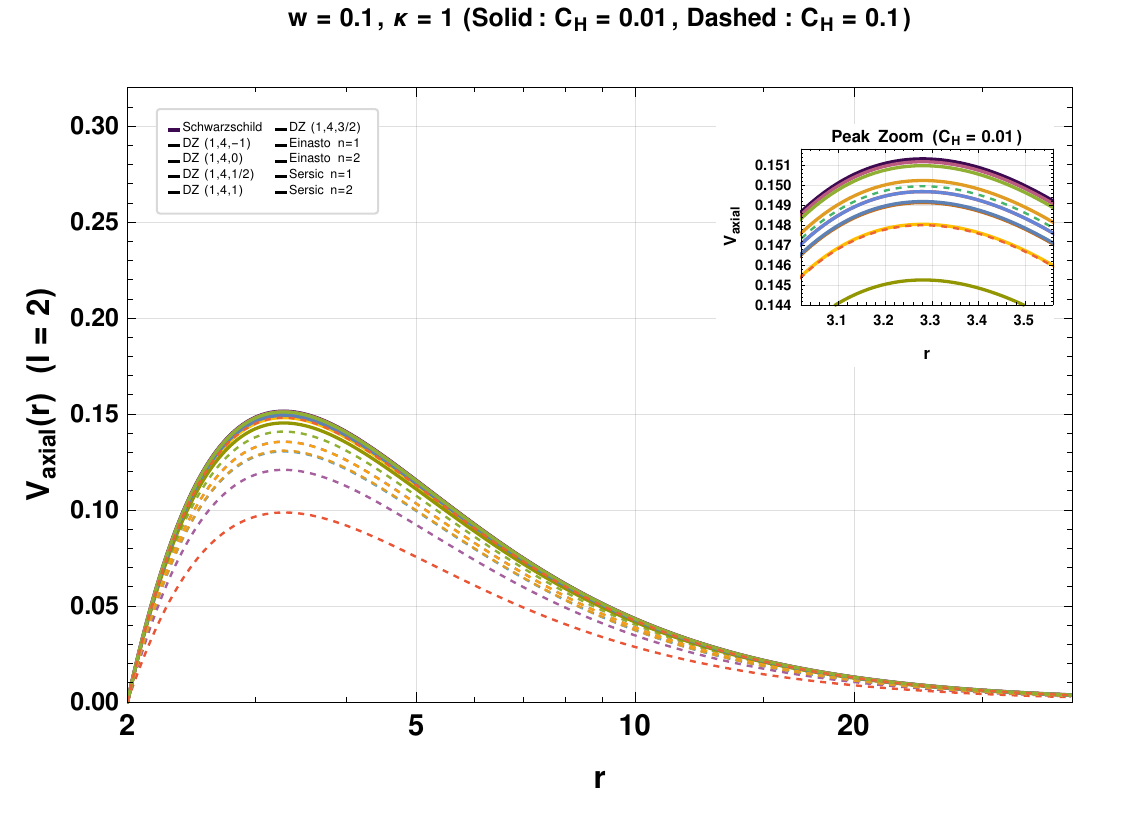}%
    \hfill
    \includegraphics[width=0.49\linewidth]{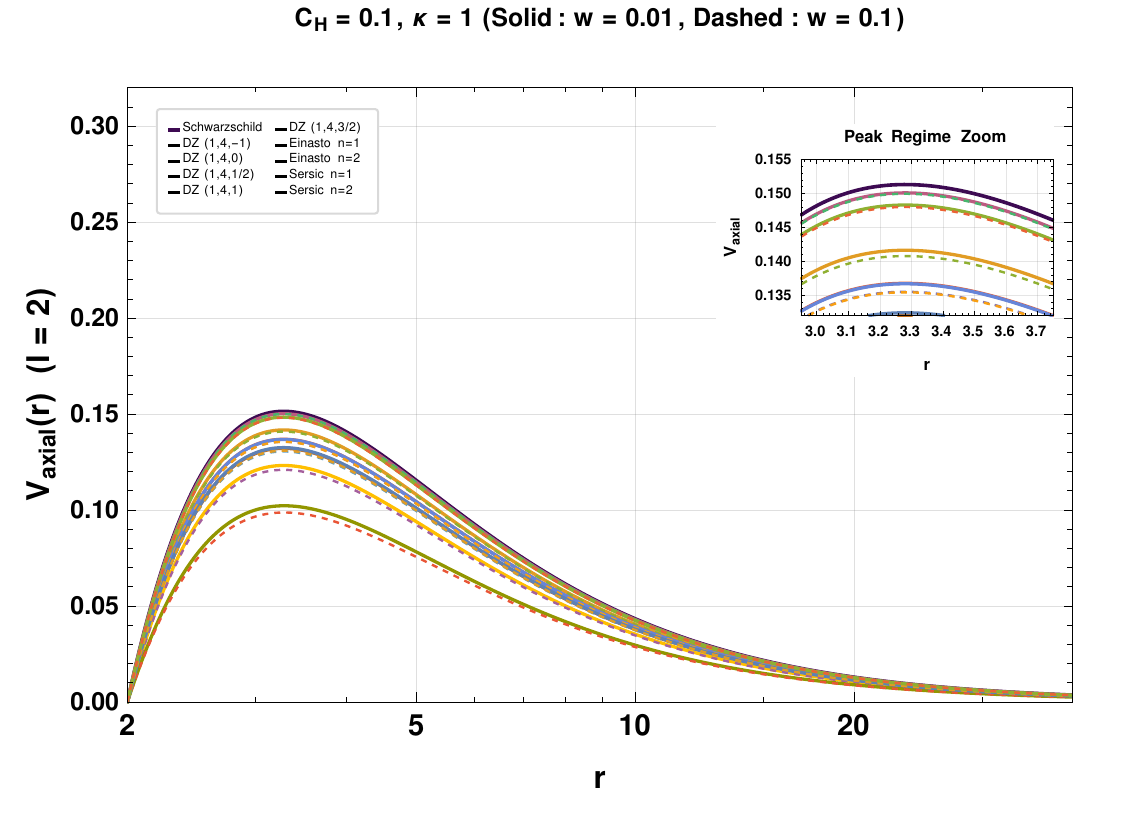}
    \caption{Axial gravitational potential $V_{\mathrm{axial}}(r)$ for
    $\ell=2$ and different dark matter density profiles. The left panel
    varies the halo compactness $C_H$ at fixed $w=0.1$, and the right
    panel varies $w$ at fixed $C_H=0.1$.}
    \label{1h}
\end{figure}

\noindent We now examine the radial behaviour of the axial
effective potential for the different halo profiles.
Figure~\ref{1h} shows the dependence of the potential on the
halo compactness $C_H$ and the radial equation-of-state parameter
$w$. For all the profiles shown, the potential vanishes at the
horizon, rises to a single maximum, and decreases towards zero
at large radii. Compared with the Schwarzschild case, the halo
lowers the potential barrier and shifts its maximum slightly
outwards. Within the DZ family, the peak height decreases as
the inner slope $\gamma$ increases. The potentials for the
DZ $(1,4,0)$ and Einasto ($n=1$) profiles nearly coincide.

\noindent Increasing $w$ from $0.01$ to $0.1$ lowers the potential
barrier. The reduction is particularly small for the Einasto
and S\'ersic profiles. A more appreciable
reduction in the peak height occurs when $C_H$ increases from
$0.01$ to $0.1$. Among the profiles considered, the DZ
$(1,4,3/2)$ profile exhibits the greatest sensitivity to
variations in either parameter.

\subsection{Quasinormal modes and linear stability}

\noindent Having established the absence of exponentially growing
axial modes, we investigate the characteristic
oscillation frequencies and damping times of the perturbations, encoded in the QNM spectrum. We compute the QNMs corresponding to axial gravitational perturbations of black holes embedded in a dark matter halo and examine if the halo density profiles and their
associated parameters can distinguish these spacetimes from the Schwarzschild black hole and from each other. Here, we employ two methods, namely the Pad\'e-resummed thirteenth-order WKB approximation~\cite{SchutzWill1985, IyerWill1987, MatyjasekOpala2017, Konoplya2019}
and the spectral collocation method~\cite{Jansen2017} (see Appendix  \ref{methods}). We first compare the frequencies obtained by
the two methods for the fundamental $\ell=2$ mode. We then
compare WKB frequencies computed from the numerical and
PS metrics to assess how the metric approximation
affects the spectrum.
\begin{table}[htbp]
\centering
\renewcommand{\arraystretch}{1.1}
\setlength{\tabcolsep}{7pt}
\begin{tabular}{lcccc}
\hline\hline
Halo profile
& $\omega_{\rm WKB}$
& $\omega_{\rm Spectral}$
& $|\delta_{\rm Re}|(\%)$
& $|\delta_{\rm Im}|(\%)$\\
\hline
Dekel-Zhao ($\gamma=-1$)
& $0.360019-0.085715i$
& $0.360018-0.085712i$
& 0.00028 & 0.00350 \\

Dekel-Zhao ($\gamma=0$)
& $0.353259-0.084106i$
& $0.353257-0.084102i$
& 0.00057 & 0.00476 \\

Dekel-Zhao ($\gamma=1/2$)
& $0.346571-0.082512i$
& $0.346570-0.082508i$
& 0.00029 & 0.00485 \\

Dekel-Zhao ($\gamma=1$)
& $0.333604-0.079398i$
& $0.333603-0.079394i$
& 0.00030 & 0.00504 \\

Dekel-Zhao ($\gamma=3/2$)
& $0.301431-0.071427i$
& $0.301429-0.071424i$
& 0.00066 & 0.00420 \\

Einasto ($n=1$)
& $0.353155-0.084081i$
& $0.353153-0.084077i$
& 0.00057 & 0.00476 \\

Einasto ($n=2$)
& $0.371619-0.088477i$
& $0.371620-0.088477i$
& 0.00027 & 0.00000 \\

S\'ersic ($n=1$)
& $0.347099-0.082639i$
& $0.347095-0.082632i$
& 0.00115 & 0.00847 \\

S\'ersic ($n=2$)
& $0.369192-0.087899i$
& $0.369193-0.087898i$
& 0.00027 & 0.00114 \\
\hline\hline
\end{tabular}
\caption{Comparison of the fundamental QNM (axial, $\ell=2$ case) frequencies obtained
using the WKB and spectral methods for different halo density profiles.
The parameters are fixed at $a=1000 M_{BH}$, $C_H=0.1$, $w=0.1$ and $\kappa=1$.}\label{tab:WKB_spectral_comparison}
\end{table}

\noindent Table~\ref{tab:WKB_spectral_comparison} shows excellent agreement between the
QNM frequencies computed with the WKB and spectral
methods for all halo density profiles at $C_H=0.1$ and $w=0.1$. For every profile, the relative discrepancy $\delta \left( =\frac{\left|\omega_{\rm WKB}-\omega_{\rm Spectral}\right|}{|\omega_{\rm Spectral}|}\times 100\%\right)$ remains below $0.01\%$. At fixed
compactness and radial pressure parameter, changing the halo density
profile affects both the oscillation frequency $\mathrm{Re}\,\omega$
and the damping rate $|\mathrm{Im}\,\omega|$. The size of this effect
depends on the profiles being compared. For example, the
DZ $(1,4,0)$ and Einasto $n=1$ profiles yield nearly identical
frequencies, whereas DZ profiles with higher $\gamma$ values give lower
oscillation frequencies and slower decay.

\begin{table}[ht]
\centering
\renewcommand{\arraystretch}{1.1}
\setlength{\tabcolsep}{7pt}
\begin{tabular}{lcccc}
\hline\hline
Halo profile
& $\omega_{\rm WKB}$ (Numerical)
& $\omega_{\rm WKB}$ (Analytical)
& $|\delta_{\rm Re}|(\%)$
& $|\delta_{\rm Im}|(\%)$\\
\hline
Dekel-Zhao ($\gamma=-1$)
& $0.360019-0.085715i$
& $0.360019-0.085716i$
& 0.00000 & 0.00117 \\

Dekel-Zhao ($\gamma=0$)
& $0.353259-0.084106i$
& $0.353259-0.084106i$
& 0.00000 & 0.00000 \\

Dekel-Zhao ($\gamma=1/2$)
& $0.346571-0.082512i$
& $0.346572-0.082512i$
& 0.00029 & 0.00000 \\

Dekel-Zhao ($\gamma=1$)
& $0.333604-0.079398i$
& $0.333606-0.079398i$
& 0.00060 & 0.00000 \\

Dekel-Zhao ($\gamma=3/2$)
& $0.301431-0.071427i$
& $0.301444-0.071430i$
& 0.00431 & 0.00420 \\

Einasto ($n=1$)
& $0.353155-0.084081i$
& $0.353155-0.084082i$
& 0.00000 & 0.00119 \\

Einasto ($n=2$)
& $0.371619-0.088477i$
& $0.371619-0.088478i$
& 0.00000 & 0.00113 \\

S\'ersic ($n=1$)
& $0.347099-0.082639i$
& $0.347100-0.082640i$
& 0.00029 & 0.00121 \\

S\'ersic ($n=2$)
& $0.369192-0.087899i$
& $0.369192-0.087900i$
& 0.00000 & 0.00114 \\
\hline\hline
\end{tabular}
\caption{Comparison of the fundamental QNM (axial, $\ell=2$ case) frequencies obtained
using the WKB method in numerical and analytical cases for different halo density profiles.
The parameters are fixed at $a=1000 M_{BH}$, $C_H=0.1$, $w=0.1$ and $\kappa=1$.}\label{tab:Num_Analyt_comparison}
\end{table}

\noindent Table~\ref{tab:Num_Analyt_comparison} examines how accurately
the approximate PS metric reproduces the QNM
frequencies of the numerically determined metric. For this comparison, the PS approximation is
evaluated by retaining contributions through
cubic order in $C_H$ in the logarithmic lapse
correction, thereby improving the accuracy of
the approximate background metric. We use the WKB
method for both metrics to isolate the effect of approximating the
background geometry. For the halo profiles considered at \(C_H=0.1\) and \(w=0.1\), the maximum relative differences in the oscillation frequency and damping rate are approximately \(0.0043\%\) and \(0.0042\%\), respectively. This agreement supports the use of the
PS framework to estimate halo-induced changes in the
ringdown, particularly in the weak-halo regime relevant to
astrophysical applications, where $C_H\lesssim10^{-4}$ \cite{Cardoso2022}.

\begin{figure}[ht]
    \centering
    \begin{subfigure}{0.48\textwidth}
        \centering
        \includegraphics[width=\linewidth]{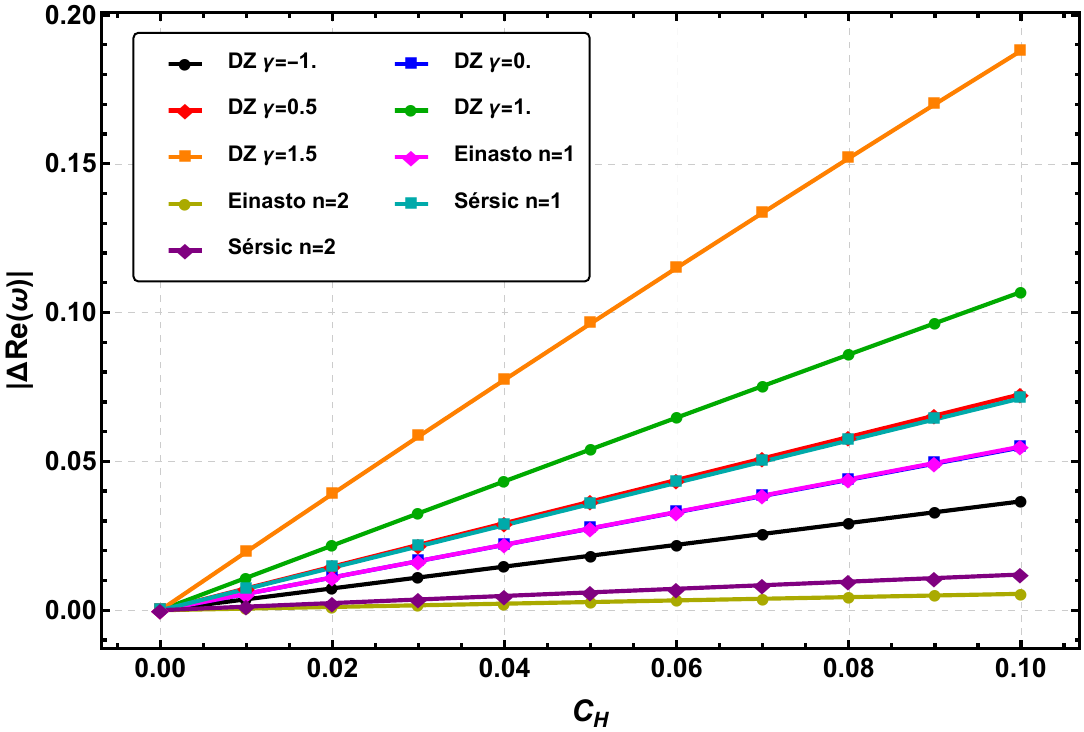}
    \end{subfigure}
    \hfill
    \begin{subfigure}{0.48\textwidth}
        \centering
        \includegraphics[width=\linewidth]{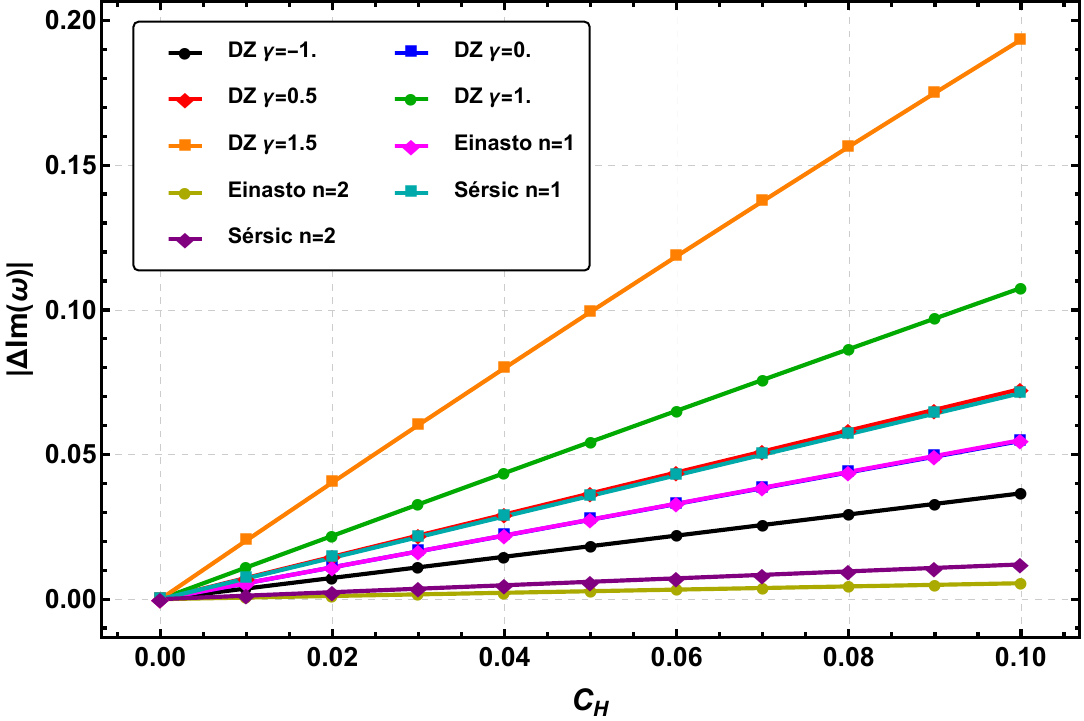}
    \end{subfigure}
    \caption{Relative shifts in the real (left) and imaginary (right)
    parts of the $\ell=2$ QNM frequencies from their Schwarzschild
    values, shown as functions of halo compactness $C_H$ for different
    dark matter density profiles at fixed $w=0.1$.}
    \label{fig:SUP}
\end{figure}

\begin{figure}[ht]
    \centering
    \begin{subfigure}{0.48\textwidth}
        \centering
        \includegraphics[width=\linewidth]{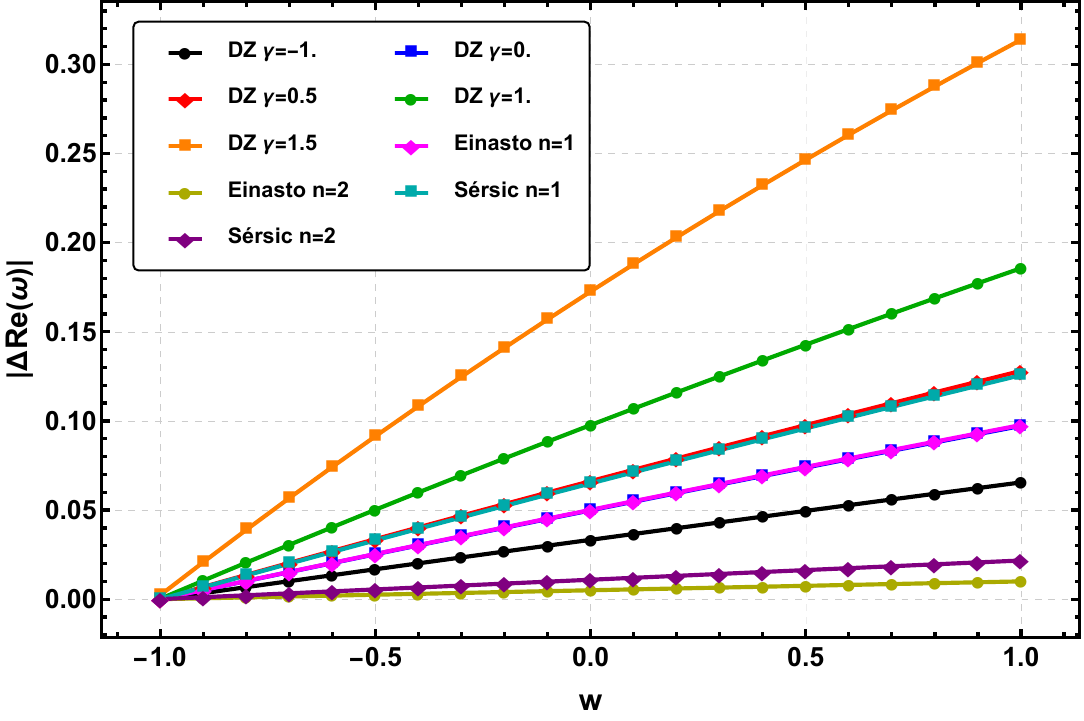}
    \end{subfigure}
    \hfill
    \begin{subfigure}{0.48\textwidth}
        \centering
        \includegraphics[width=\linewidth]{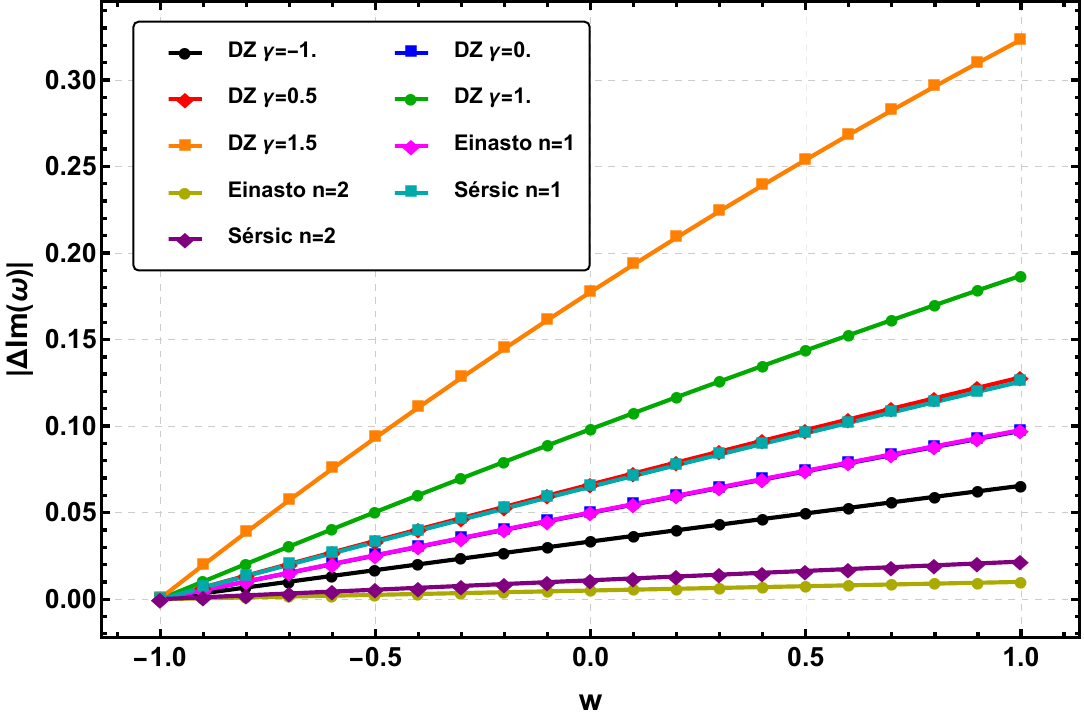}
    \end{subfigure}
    \caption{Relative shifts in the real (left) and imaginary (right)
    parts of the $\ell=2$ QNM frequencies from their Schwarzschild
    values. Both panels show how these shifts vary with the equation-of-state
    parameter $w$ for different dark matter density profiles at fixed halo
    compactness $C_H=0.1$.}
    \label{fig:SUP1}
\end{figure}

\noindent Figures~\ref{fig:SUP} and~\ref{fig:SUP1} show the relative variations ($|\Delta \omega|$) in the real and imaginary parts of the QNM frequencies measured with respect to the Schwarzschild black hole across dark matter density profiles parameterised by shape indices $\gamma$ and $n$ (with $\alpha$ and $\beta$ held fixed in case of DZ). In particular, Fig.~\ref{fig:SUP} presents $|\Delta \omega|$ as a function of the compactness parameter $C_H$ at fixed $w$, restricted to the regime of $C_H$ where numerical and analytical results agree. Both $|\Delta\operatorname{Re}(\omega)|$ and
$|\Delta\operatorname{Im}(\omega)|$ increase monotonically with $C_H$.
The increase is slowest for the Einasto profile with $n=2$ and steepest for the DZ $(1,4,\tfrac{3}{2})$ profile, with noticeable departures from linearity in the latter case. Also, we observe near-degeneracy between the Einasto ($n=1$) and DZ $(1,4,0)$ profiles, as well as the close agreement between the S\'ersic ($n=1$) and DZ $(1,4,\frac{1}{2})$ profiles. 

\noindent Figure~\ref{fig:SUP1} illustrates the relative variations ($|\Delta \omega|$) as a function of $w$ at fixed $C_H$. Increasing $w$ yields a monotonic rise in both $|\Delta \operatorname{Re}(\omega)|$ and $|\Delta \operatorname{Im}(\omega)|$, with the variation being smallest for the Einasto ($n=2$) profile and reaching its maximum for DZ at larger values of $\gamma$. The close correspondence across distinct profiles, specifically between Einasto ($n=1$) and DZ $(1,4,0)$, as well as between S\'ersic and DZ $(1,4,\frac{1}{2})$ persists under variations in $w$ as well. For completeness, we extend the range of the radial equation-of-state parameter to negative values in Fig.~\ref{fig:SUP1}. In the limiting case \(w=-1\), the leading common redshift vanishes, although subleading corrections associated with the local matter distribution may persist. Overall, varying $C_H$ and $w$ produces qualitatively similar trends in the QNM spectrum in certain DM profiles. 

\noindent The dependence of the axial QNM spectrum on halo shape differs
across the three profile families. For the cored Einasto and weakly
cusped S\'ersic profiles, increasing the shape index $n$ brings both the
oscillation frequencies and damping rates closer to the Schwarzschild
values. For the DZ family, increasing the inner-slope parameter
$\gamma$ produces larger departures from the Schwarzschild spectrum.
This trend persists in the presence of radial pressure, extending
earlier results for DZ halos.

\section{Light-ring observables}\label{sec9} 

\noindent We now examine how the halo compactness $C_H$ and the
equation-of-state parameter $w$ affect the angular velocity
$\Omega_{\mathrm{LR}}$ and the Lyapunov exponent
$\lambda_{\mathrm{LR}}$ of the unstable light ring. These
quantities determine the leading oscillation frequency and
damping rate of the axial QNMs in the eikonal limit
\cite{CardosoGeodesic2009}. The angular velocity also determines
the critical impact parameter through $b_{\rm cr}=1/\Omega_{\mathrm{LR}}$,
linking it to the apparent size of the black hole shadow.

\begin{figure}[ht]
    \centering
    \begin{subfigure}{0.48\textwidth}
        \centering
        \includegraphics[width=\linewidth]{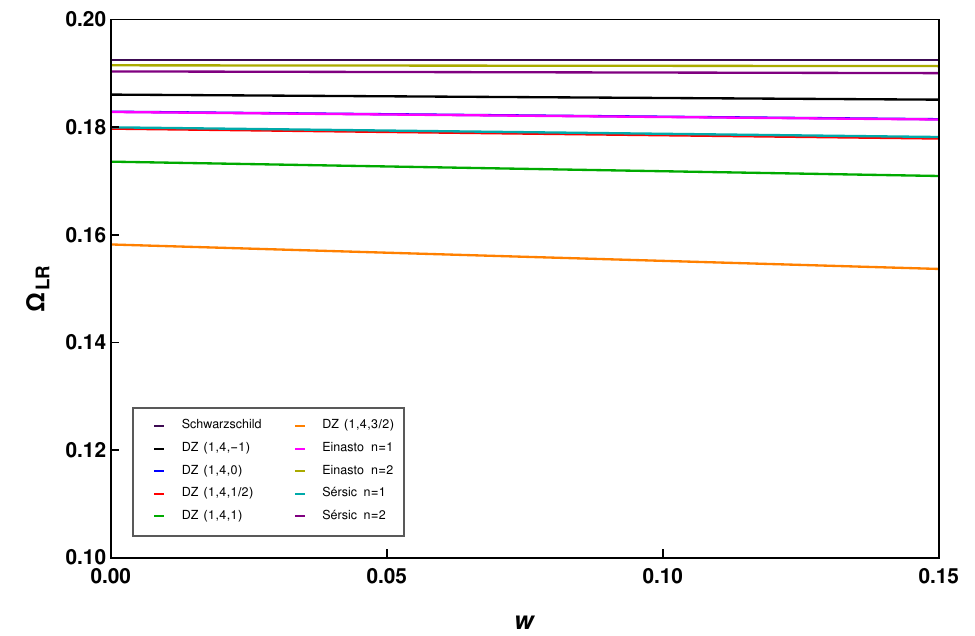}
    \end{subfigure}
    \hfill
    \begin{subfigure}{0.48\textwidth}
        \centering
        \includegraphics[width=\linewidth]{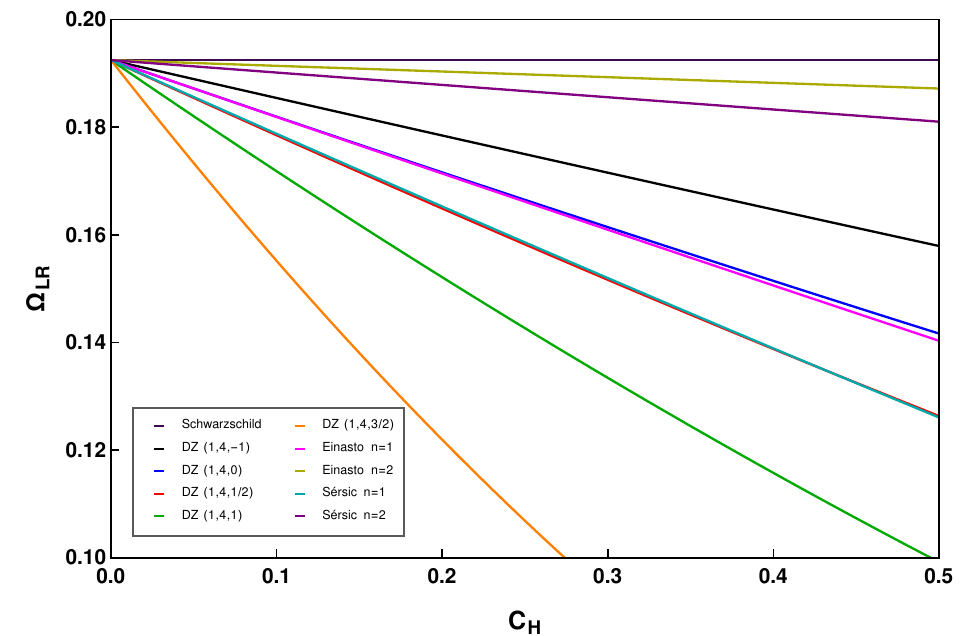}
    \end{subfigure}
    \caption{Light-ring angular frequency $\Omega_{\mathrm{LR}}$ for
    different dark matter density profiles. The left panel shows its
    dependence on the equation-of-state parameter $w$ at fixed $C_H=0.1$, while the right panel shows
    its dependence on the halo compactness $C_H$ at fixed $w=0.1$. Both panels use $\kappa=1$,
    $r_{\mathrm{in}}=2M_{\mathrm{BH}}$, and $a=1000M_{\mathrm{BH}}$.}
    \label{1k}
\end{figure}

\noindent Figure~\ref{1k} illustrates the dependence of the light-ring 
angular velocity $\Omega_{\mathrm{LR}}$ on the radial equation-of-state 
parameter $w$ and halo compactness $C_H$. Over the ranges
shown, changes in $C_H$ have a more pronounced effect on
$\Omega_{\rm LR}$ than changes in $w$. Increasing $w$ slightly
lowers $\Omega_{\rm LR}$ for most profiles. Within the DZ family,
this effect becomes more pronounced as the inner slope $\gamma$
increases. For the Einasto and S\'ersic profiles and for DZ
profiles with small values of $\gamma$, $\Omega_{\rm LR}$
decreases approximately linearly with $C_H$, consistent with
the leading-order redshift correction. Departures from this
linear behaviour become more pronounced for steeper DZ cusps.
The decrease in $\Omega_{\rm LR}$ corresponds to a lower orbital
frequency of photons on the unstable circular orbit, as measured
by an observer at infinity.

\begin{figure}[ht]
    \centering
    \begin{subfigure}{0.48\textwidth}
        \centering
        \includegraphics[width=\linewidth]{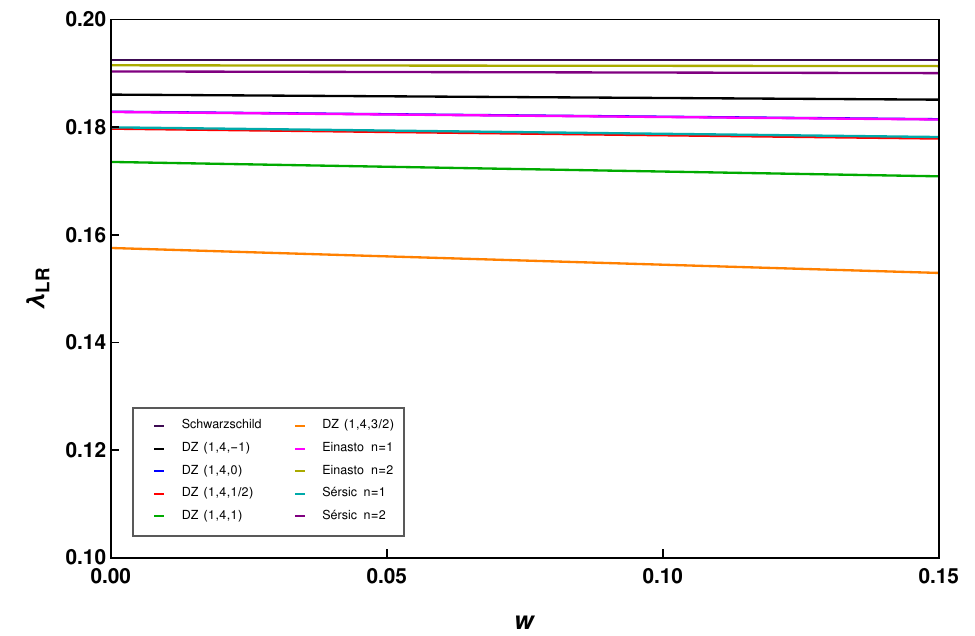}
    \end{subfigure}
    \hfill
    \begin{subfigure}{0.48\textwidth}
        \centering
        \includegraphics[width=\linewidth]{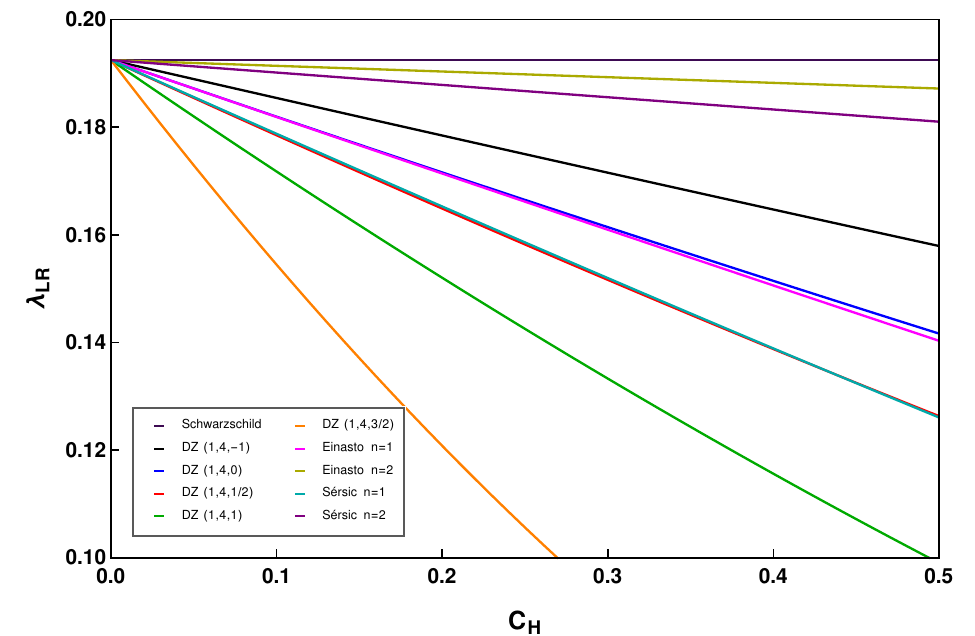}
    \end{subfigure}
    \caption{Light-ring Lyapunov exponent $\lambda_{\mathrm{LR}}$ for
    different dark matter density profiles. The left panel shows how
    $\lambda_{\mathrm{LR}}$ varies with the equation-of-state parameter
    $w$ at fixed $C_H=0.1$, while the right panel shows how it varies
    with the halo compactness $C_H$ at fixed $w=0.1$. Both panels use $\kappa=1$, $r_{\mathrm{in}}=2M_{\mathrm{BH}}$,
    and $a=1000M_{\mathrm{BH}}$.}
    \label{1l}
\end{figure}

\noindent Figure~\ref{1l} illustrates the variation of the Lyapunov 
exponent $\lambda_{\mathrm{LR}}$ with the radial equation-of-state 
parameter $w$ and halo compactness $C_H$. Like $\Omega_{\rm LR}$,
$\lambda_{\rm LR}$ decreases gradually with increasing $w$ and
varies more appreciably with $C_H$. The similarity in their
behaviour arises primarily from the common factor
$\sqrt{f(r_{\rm LR})}/r_{\rm LR}$. The Lyapunov exponent also
depends explicitly on the local density and its radial gradient
through $m'(r_{\rm LR})$ and $m''(r_{\rm LR})$.
These contributions become more pronounced for steeper cusps.
A smaller $\lambda_{\rm LR}$ implies a longer instability
timescale for radial perturbations of the circular photon orbit
and, in the eikonal limit, slower damping of the associated QNMs.

\begin{table}[htbp]
\centering
\renewcommand{\arraystretch}{1.1}
\setlength{\tabcolsep}{5pt}
\begin{tabular}{lcccc}
\hline\hline
Halo profile & $\omega_{\rm WKB}$
& $\omega_{\rm eik}$
& $|\delta_{\rm Re}|$ (\%) & $|\delta_{\rm Im}|$ (\%)\\
\hline
Dekel-Zhao ($\gamma=-1$) & $3.78929-0.092619i$ & $3.80106-0.092709i$ & $0.310$ & $0.097$ \\
Dekel-Zhao ($\gamma=0$) & $3.71813-0.090879i$ & $3.72968-0.090968i$ & $0.310$ & $0.098$ \\
Dekel-Zhao ($\gamma=1/2$) & $3.64774-0.089156i$ & $3.65907-0.089244i$ & $0.310$ & $0.099$ \\
Dekel-Zhao ($\gamma=1$) & $3.51113-0.085791i$ & $3.52204-0.085874i$ & $0.310$ & $0.097$ \\
Dekel-Zhao ($\gamma=3/2$) & $3.17079-0.077144i$ & $3.18062-0.077220i$ & $0.309$ & $0.098$ \\
Einasto ($n=1$) & $3.71704-0.090853i$ & $3.72859-0.090941i$ & $0.310$ & $0.097$ \\
Einasto ($n=2$) & $3.91138-0.095603i$ & $3.92353-0.095696i$ & $0.310$ & $0.097$ \\
S\'ersic ($n=1$) & $3.65330-0.089294i$ & $3.66466-0.089381i$ & $0.310$ & $0.097$ \\
S\'ersic ($n=2$) & $3.88583-0.094978i$ & $3.89791-0.095071i$ & $0.310$ & $0.098$ \\
\hline\hline
\end{tabular}
\caption{Fundamental axial gravitational QNM frequencies and their eikonal
estimates for $\ell=20$, $C_H=0.1$, $w=0.1$, $\kappa=1$,
$a=1000M_{\rm BH}$, and $r_{\rm in}=2M_{\rm BH}$.
We use $\omega_{\rm eik}=(\ell+1/2)\Omega_{\rm LR}
-i\lambda_{\rm LR}/2$. The absolute percentage differences
are computed from the displayed frequencies, with the corresponding
eikonal estimates as reference values.}
\label{tab:QNM_LR_comparison}
\end{table}

\noindent Table~\ref{tab:QNM_LR_comparison} compares the fundamental
axial QNM frequencies obtained using the WKB approximation at
$\ell=20$ with the corresponding eikonal estimates. For all nine
profiles, the WKB oscillation frequencies are approximately
$0.31\%$ lower than $20.5\,\Omega_{\rm LR}$. The damping rates
agree more closely with $\lambda_{\rm LR}/2$, with relative
differences of about $0.10\%$. These small discrepancies are
consistent with finite-$\ell$ corrections to the leading eikonal
relation. The WKB calculation takes into account the full axial
effective potential at the chosen value of $\ell$.

\noindent The near-degeneracies observed for the fundamental
$\ell=2$ mode persist at $\ell=20$. For the parameters considered
in Table~\ref{tab:QNM_LR_comparison}, the WKB oscillation frequencies
and damping rates differ by approximately $0.03\%$ between
DZ $(1,4,0)$ and Einasto ($n=1$), and by approximately $0.15\%$
between DZ $(1,4,1/2)$ and deprojected S\'ersic ($n=1$).
In each comparison, we use the corresponding DZ result as the
reference. These similarities can be understood from the leading
halo redshift in the dilute, extended-halo limit. 

\section{Summary and conclusions}\label{sec10}

\noindent We studied static, spherically symmetric black holes surrounded
by anisotropic dark matter halos with radial pressure $P_r=w\rho^\kappa$.
We compared Dekel-Zhao, Einasto, and deprojected S\'ersic profiles
with a common inner cutoff. Using numerical solutions and a
post-Schwarzschild expansion, we examined the spacetime geometry,
energy conditions, and circular geodesics. We also assessed axial
stability under the irrotational matter prescription and computed the
fundamental quasinormal mode frequencies. Our principal findings
are as follows.

\begin{itemize}

\item \textbf{Geometry and halo structure:}
For the configurations studied, the cutoff at $r_{\rm in}=2M_{\rm BH}$
preserves the horizon at $r_{\rm H}=2M_{\rm BH}$. The Kretschmann
scalar diverges at the centre and approaches
$48(M_{\rm BH}+M_{\rm DM})^2/r^6$ at large radii. Increasing either
the halo compactness $C_H$ or the equation-of-state parameter $w$ lowers the
exterior metric function $f(r)$ over the ranges studied. Its
deviation from Schwarzschild grows with $\gamma$ for DZ halos and
decreases as $n$ increases for Einasto and S\'ersic
halos. The PS and numerical solutions agree closely at low compactness.
At higher compactness, the accuracy of the expansion depends on the
halo profile.

\item \textbf{Orbital radii and frequencies:}
For the extended DZ $(1,4,0)$ halo with $P_r=w\rho$, the fractional shifts in the
light-ring and ISCO radii are of order $C_H(M_{\rm BH}/a)^2$.
The angular frequencies $\Omega_{\rm LR}$, $\Omega_{\rm ISCO}$, and
the Lyapunov exponent $\lambda_{\rm LR}$ share a leading fractional
shift of $-(1+w)C_H/2$. Thus, for $a\gg M_{\rm BH}$, the halo can appreciably
redshift these frequencies while leaving the orbital radii close to
their Schwarzschild values.

\item \textbf{Local bounds on radial pressure:}
For $\kappa=1$, $C_H=0.1$, and $a=1000M_{\rm BH}$, the
requirement $|P_t|\leq\rho$ of the dominant
energy condition gives $w\lesssim 0.1671$ for DZ $(1,4,-1)$ and
$w\lesssim 0.2839$ for DZ $(1,4,3/2)$ at the
Schwarzschild reference radius $r=3M_{\rm BH}$.
The upper bounds on $w$ for the other profiles lie between these
values. Our fiducial value $w=0.1$ satisfies the condition at
this radius for all profiles considered. These bounds are local. The DEC is violated sufficiently
close to the horizon. For $0<w<1$, the Einasto and deprojected
S\'ersic profiles also violate the tangential NEC sufficiently
far out if extended to infinity.

\item \textbf{Axial stability and ringdown:}
Under the irrotational prescription, for $\ell\geq2$ and $P_r\leq\rho$, positivity of the axial potential
throughout the static exterior excludes exponentially growing axial
modes. The thirteenth-order WKB--Pad\'e and spectral calculations
agree to within $0.01\%$ for both components of the fundamental
$\ell=2$ frequencies at $C_H=w=0.1$. Over the ranges studied,
increasing $C_H$ or
$w$ lowers the potential barrier, reduces the oscillation frequency,
and lengthens the damping time. At $\ell=20$, the light-ring estimates
$\omega_R\simeq (\ell + 1/2)\Omega_{\rm LR}$ and
$|\omega_I|\simeq\lambda_{\rm LR}/2$ reproduce these trends.

\item \textbf{Near-degeneracy of distinct halo profiles:}
For dilute, extended halos with $P_r=w\rho$, we find that
the DZ $(1,4,0)$ and Einasto $(n=1)$ profiles yield identical
leading-order gravitational redshifts, while those corresponding
to the DZ $(1,4,1/2)$ and deprojected S\'ersic $(n=1)$ profiles
are nearly equal. This provides an analytical explanation for
the near-degeneracies observed in their light-ring frequencies
and helps account for the corresponding similarities in their
axial QNM spectra.
\end{itemize}

\noindent
Previous investigations have demonstrated that
the gravitational redshift associated with a
surrounding matter distribution accounts for
a substantial fraction of the environmental
corrections to black hole
ringdown.
Nearly degenerate ringdown spectra have also
been reported for different combinations of
halo compactness and density profile
parameters.
Our results show that such near-degeneracies
can arise across distinct families of density
profiles even at fixed halo mass, scale radius,
and radial equation of state. 

\noindent
Consequently, the leading frequency shifts alone
may provide limited information about the
detailed radial distribution of dark matter.
Further information may be contained in
higher-order corrections and in observables
sensitive to the local density and its radial
gradient. It would therefore be interesting to
investigate whether the near-degeneracies
identified here persist for rotating black holes,
alternative matter prescriptions, and more
compact halo configurations. Complementary
observables, including tidal responses and
polar perturbations, may also help distinguish
between these matter distributions.

\section*{Acknowledgements}

The authors express their gratitude to Prof.~Sayan Kar for suggesting the central idea of this study, engaging in helpful discussions, and providing constructive feedback on the manuscript. AD gratefully acknowledges the support of IIT Kharagpur through its Institute Postdoctoral Fellowship. ABM thanks IIT Kharagpur for awarding him the Senior Research Fellowship.

\begin{appendices}
\titlelabel{Appendix A:\quad}
  \section{Methods for computing QNMs} \label{methods}
\noindent There are numerous analytic, semi-analytic and numerical schemes that can be used to obtain the QNM frequencies. Here, we briefly discuss the two methods we have employed to compute the QNM frequencies.\\

\noindent $\bullet$ {\em \textbf{Spectral method}}~: The spectral method is a numerical approach for solving eigenvalue problems associated with differential equations that involves expressing the perturbation equations as a finite expansion in terms of global basis functions (here Chebyshev polynomials). First, we examine the asymptotic behaviour of the radial perturbation function $\psi(r)$ near the horizon and at infinity. Then we introduce a suitable ansatz and define a new radial function $X(r)$ that explicitly incorporates the required boundary conditions (purely ingoing waves at the event horizon and purely outgoing waves at spatial infinity):
\begin{equation}
    \psi(r)=\exp(i \omega r_*)\left(\frac{r-\mathrm{r}_\mathrm{in}}{r}\right)^{-\frac{2i\omega \mathrm{r}_\mathrm{in}}{\sqrt{\mathrm{r}_\mathrm{in} f'(\mathrm{r}_\mathrm{in})}}}X(r)
\end{equation}
where  $r_*$ is the tortoise coordinate. Now, we map the semi-infinite range from the horizon ($\mathrm{r}_\mathrm{in}$) to spatial infinity onto a finite interval $[-1,1]$, suitable for the Chebyshev grid, using the coordinate $x=1-2\mathrm{r}_\mathrm{in}/r$. We expand $X$ in a basis of  $C_i(x)$ (Chebyshev polynomials of the first kind) \cite{Jansen2017}
\begin{equation}
    X(x) \approx \sum_{i=0}^{N} X(x_i)\, C_i(x).
\end{equation}
Here $x_i$ are the Chebyshev--Gauss collocation points, $x_i = \cos\!\left(\frac{(2i+1)\pi}{2(N+1)}\right)$, ($i = 0,1,2,\dots,N$). The equation is now discretised and takes the form
\begin{equation}
    c_2(x_i,\omega)\,X''(x_i) + c_1(x_i,\omega)\,X'(x_i) + c_0(x_i,\omega)\,X(x_i) = 0, \label{sp1}
\end{equation}
where primes denote derivatives with respect to $x$. We expand each coefficient function as $c_k(x,\omega) = \sum_{a=0}^{p} c_{a,k}(x)\,\omega^{a}$, with $p$ being the highest power of $\omega$ in Eq.~\eqref{sp1}. Using these coefficients, we construct the matrices
\begin{equation}
    (M_a)_{ij} = c_{a,0}\,D^{(0)}_{ij} + c_{a,1}\,D^{(1)}_{ij} + c_{a,2}\,D^{(2)}_{ij}, \qquad a = 0,1,\dots,p, \label{c_aa}
\end{equation}
where, $D^{(n)}_{ij}$ denotes n-th derivative of $C_i(x_j)$. Eq. \eqref{sp1} can be expressed as a matrix polynomial eigenvalue problem
\begin{equation}
    \left(M_0 + \omega M_1 + \omega^2 M_2 + \cdots + \omega^{p} M_p\right)X = 0. \label{sp2}
\end{equation}
Eq. \eqref{sp2} is then solved to get the QNMs ($\omega$).\\

\noindent $\bullet$ {\em \textbf{WKB method}}~: The Wentzel--Kramers--Brillouin (WKB) approximation provides a semi-analytical approach for determining QNM frequencies. Originally introduced into black hole perturbation theory by Schutz and Will \cite{SchutzWill1985}, the method relies on matching the asymptotic WKB solutions on either side of the effective potential barrier. In particular, the potential is expanded in a Taylor series about its maximum, located at $r_*=r_*^{(0)}$, where $V'(r_*^{(0)})=0$. By matching the WKB solutions and their derivatives across the turning points, one obtains the following condition:
\begin{equation}
    \frac{i(\omega^2-V_0)}{\sqrt{-2 V_0''}}
    -\sum_{i=2}^{k}\Lambda_i
    =\left(n_0 +\frac{1}{2}\right),
    \qquad n_0 =0,1,2,\ldots,
    \label{wkb2}
\end{equation}
where $V_0\equiv V(r_*^{(0)})$ denotes the maximum value of the effective potential, and $V_0''$ represents its second derivative with respect to the tortoise coordinate, evaluated at the potential maximum. Here, $n_0$ is the overtone number, with $n_0 =0$ corresponding to the fundamental mode, while $\Lambda_i$ denote the higher-order WKB correction terms. The expressions for the third-, sixth-, and thirteenth-order WKB corrections can be found in \cite{IyerWill1987}, \cite{Konoplya2003}, and \cite{MatyjasekOpala2017}, respectively.

\noindent To further improve the accuracy and convergence properties of the WKB approximation, we employ the Padé resummation technique. Following \cite{Konoplya2019}, we introduce a formal expansion parameter $\epsilon$ into the higher-order WKB expression for the squared QNM frequency, writing
\begin{equation}
P_k(\epsilon)=\left[V_0+
\Lambda_2(K^2)\epsilon^2+
\Lambda_4(K^2)\epsilon^4+\cdots\right]
-iK\sqrt{-2V_0''}
\left[
\epsilon+\Lambda_3(K^2)\epsilon^3
+\Lambda_5(K^2)\epsilon^5+\cdots
\right],
\label{pade1}
\end{equation}
where $K=n_0 +1/2$ for modes with positive real frequency. The polynomial order $k$ corresponds to the order of the WKB approximation, while the auxiliary parameter $\epsilon$ keeps track of the successive correction orders. The original WKB result is recovered by setting $\epsilon=1$, such that $\omega^2=P_k(1)$. The Padé approximant is subsequently constructed as a rational function of the form
\begin{equation}
P_{\tilde n/\tilde m}(\epsilon)=
\frac{Q_0+Q_1\epsilon+\cdots+Q_{\tilde n}\epsilon^{\tilde n}}
{R_0+R_1\epsilon+\cdots+R_{\tilde m}\epsilon^{\tilde m}},
\label{pade2}
\end{equation}
where the coefficients $Q_j$ and $R_j$ are determined by requiring that the Taylor expansion of the rational function reproduces the polynomial $P_k(\epsilon)$ through the $k$-th order. The numerator and denominator orders satisfy $\tilde n+\tilde m=k$. The Padé-improved estimate of the squared QNM frequency is then obtained by evaluating the rational function at $\epsilon=1$:
\begin{equation}
\boxed{
\omega^2=P_{\tilde n/\tilde m}(1).
}
\label{pade3}
\end{equation}
For a given WKB order, different Padé approximants can be constructed by varying the orders of the numerator and denominator polynomials. Here, we have used 13th-order WKB (i.e. $k=13$) approximation with $\tilde n=6$, and $\tilde m=7$.

\end{appendices}

 \printbibliography

\end{document}